\documentclass[aps,nofootinbib,notitlepage,longbibliography,superscriptaddress,twocolumn,preprintnumbers]{revtex4-2}

\usepackage{amsmath,amssymb,amsfonts}
\usepackage{physics}
\usepackage{bm}
\usepackage{float}
\usepackage[T1]{fontenc}
\usepackage[utf8]{inputenc}
\usepackage{graphicx}
\usepackage{booktabs}
\usepackage[top=1.0in,bottom=1.0in,left=1.0in,right=1.0in]{geometry}
\usepackage[colorlinks,linkcolor=blue,citecolor=blue,urlcolor=blue]{hyperref}
\usepackage{subcaption}
\usepackage{ragged2e}
\usepackage[compatibility=false]{caption}
\usepackage{fancyhdr}
\usepackage{xcolor}
\usepackage[normalem]{ulem}
\DeclareCaptionJustification{justified}{\justifying}
\definecolor{notetext}{rgb}{0.7,0,0}
\definecolor{revtext}{rgb}{0,0,1}
\newif\ifnotes \notestrue
\newif\ifrev   \revtrue

\newcommand{\Nc}{N_c}

\newcommand{\conn}{\mathrm{conn}}
\newcommand{\eTwo}{e_2}
\newcommand{\eThree}{e_3}

\renewcommand{\Re}{\mathrm{Re}\,}
\renewcommand{\Im}{\mathrm{Im}\,}

\preprint{IQuS@UW-21-142}

\begin{document}

\title{Tensor network simulation of baryon structure in two-dimensional QCD}

\author{Sebastian Grieninger}
\email{segrie@uw.edu}
\affiliation{InQubator for Quantum Simulation (IQuS), Department of Physics, University of Washington, Seattle, WA 98195}
\author{Florian Hechenberger}
\email{florian.hechenberger@oeaw.ac.at}
\affiliation{Marietta Blau Institute for Particle Physics, Austrian Academy of Sciences, Vienna, 1010, Austria}
\author{Tommaso~Rainaldi}
\email{tommaso.rainaldi@stonybrook.edu}
\affiliation{Center for Nuclear Theory, Department of Physics and Astronomy, Stony Brook University, Stony Brook, New York 11794-3800, USA}
\author{Felix Ringer}
\email{felix.ringer@stonybrook.edu}
\affiliation{Center for Nuclear Theory, Department of Physics and Astronomy, Stony Brook University, Stony Brook, New York 11794-3800, USA}
\author{Ismail Zahed}
\email{ismail.zahed@stonybrook.edu}
\affiliation{Center for Nuclear Theory, Department of Physics and Astronomy, Stony Brook University, Stony Brook, New York 11794-3800, USA}

\begin{abstract}
We investigate the quark structure of single-flavor baryons using a Hamiltonian formulation of two-dimensional QCD and symmetry-preserving tensor networks. On an infinite lattice, we construct baryon momentum eigenstates whose equal-time quark correlations give access to the quasi-distributions associated with (generalized) parton distribution functions and the light-cone wavefunction. The continuum meson and baryon spectrum agrees with available discretized light-cone quantization results, providing an independent check of the bound-state calculation. The resulting quasi-distributions resolve complementary aspects of longitudinal momentum sharing, from single-quark distributions to correlations in the three-quark amplitude. With increasing baryon momentum, the quasi-PDF contracts toward light-cone support, while the real part of the three-quark amplitude peaks at equal momentum sharing. These results provide a nonperturbative Hamiltonian description of baryon structure in a confining non-Abelian gauge theory and resolve the momentum dependence needed to approach light-cone observables.

\end{abstract}

\maketitle
\tableofcontents
\thispagestyle{fancy}
\fancyhead{}
\fancyfoot{}
\renewcommand{\headrulewidth}{0pt}

\section{Introduction and Summary}
\label{sec:intro}
Quantum chromodynamics (QCD) is the fundamental theory of the strong interaction,
describing quarks and gluons interacting through a non-Abelian $SU(3)$ gauge symmetry.
Although the QCD Lagrangian is compact, the emergence of hadrons and nuclear matter from
quark and gluon degrees of freedom is a nonperturbative phenomenon involving
confinement, chiral symmetry breaking, and complex many-body dynamics. Understanding the
internal structure of baryons directly from QCD, therefore, remains one of the central
problems in modern theoretical physics.

Lattice gauge theory provides a first principles 
nonperturbative formulation of QCD. In this approach
space-time is discretized and the gauge fields are
represented by group-valued link variables connecting
lattice sites, allowing path integrals to be evaluated
numerically with Monte Carlo techniques~\cite{Wilson:1974sk}.
This framework has successfully reproduced many properties
of hadrons, including their masses, form factors and
moments of parton distributions~\cite{BMW:2008jgk,Hackett:2023rif}.
The connection between parton distributions and hadronic
form factors provides the basis for hadron
tomography~\cite{Ji:1996ek,Diehl:2003ny,Belitsky:2005qn}.
More recently, the development of quasi- and
pseudo-distributions has opened the way to the extraction
of the $x$-dependence of parton distributions from
Euclidean correlation functions~\cite{Ji:2013dva,Radyushkin:2017cyf,Ma:2017pxb}.
For recent developments in lattice parton physics,
we refer to the reviews~\cite{Ji:2020ect,Constantinou:2020pek,Cichy:2026xrh}.
Lattice QCD continues to be the primary tool for ab initio
studies of nuclear forces and multi-hadron
systems~\cite{Aoki:2023qih}.
However, lattice calculations of baryons and multi-baryon
systems remain computationally demanding due to the severe
signal-to-noise degradation of baryonic correlation
functions and, for multi-baryon systems, the rapid growth
of Wick contractions~\cite{Lepage:1989hd,Doi:2012xd}.
These challenges motivate complementary Hamiltonian
approaches in which hadron states and matrix elements
can be computed directly with tensor networks and, ultimately, quantum computers.

QCD in $1+1$ dimensions retains essential features of non-Abelian gauge dynamics,
including confinement and baryonic bound states, while remaining sufficiently tractable
for analytic and numerical studies. Tensor-network methods and matrix-product-state
techniques have recently been applied to such models, enabling simulations of non-Abelian
lattice gauge theories at finite density and providing insights into baryon formation,
hadronic scattering, and quark distribution
functions~\cite{Silvi:2019wnf,Hayata:2023pkw,Banuls:2025wiq,Barata:2025rjb}.
These approaches demonstrate that tensor-network representations can efficiently capture
the strongly correlated states of low-dimensional gauge theories. In the Schwinger model, these methods have also provided
access to the entanglement structure of the interacting
vacuum and matter at finite temperature and
density~\cite{Grieninger:2023ufa}.

Parton distribution functions (PDFs) are defined by matrix elements of operators separated
along the light cone and are therefore not directly accessible to standard Euclidean
lattice calculations. Ji's large-momentum effective theory (LaMET) construction~\cite{Ji:2013dva,Ji:2014gla} replaces the
light-cone separation by an equal-time spatial separation in a fast-moving hadron,
defining a quasi-distribution that approaches the light-cone distribution as the hadron
momentum increases. This construction is particularly natural in a Hamiltonian
formulation, where boosted hadron states and their equal-time matrix elements are obtained
directly in Minkowski signature, without analytic continuation from Euclidean
correlators. The momentum and separation dependence of the spatial equal-time
correlators can be parametrized by the Ioffe-time variable $\nu=P_z z$
and the squared spatial separation $z^2$
\cite{Braun:1994jq,Radyushkin:2017cyf,Orginos:2017kos,Radyushkin:2018nbf,Izubuchi:2018srq,Joo:2019jct}.
The corresponding quasi-distributions are defined by Fourier
transformation with respect to $z$ at fixed hadron momentum $P_z$.
For reviews of quasi-distributions, see
Refs.~\cite{Lin:2017snn,Cichy:2018mum,Constantinou:2020hdm,Ji:2020ect}.

At first sight, a Hamiltonian formulation suggests a still more direct route. Rather than
working at finite momentum and subsequently approaching the light cone, one may try to
transfer the boost to the Hamiltonian and to the measured operator, and formulate the
correlation function directly in light-front kinematics. This viewpoint is closely related
to the hadron-parton bridge discussed in Ref.~\cite{Shuryak:2026pqt} (and references therein), albeit there from a
Wilsonian effective-theory perspective, and a direct light-front construction has recently
been explored for models such as the 2D Nambu-Jona-Lasinio model~\cite{Li:2021kcs,Li:2022lyt}, and the Schwinger model 
by exact diagonalization~\cite{Grieninger:2024cdl}, tensor networks~\cite{Echevarria:2020wct,Banuls:2025wiq,Barata:2024bzk,Gustin:2025ogl,Banuls:2026san,Hormaza:2026mev,Kang:2025xpz,Araz:2026vqo,Chai:2026mdh} and quantum simulation~\cite{Li:2024nod,Chen:2025zeh}. In the context of quantum computations, the light-front formulation and partonic observables were previously considered in~\cite{Lamm:2019uyc,Perez-Salinas:2020nem,Briceno:2020rar,Kreshchuk:2020dla,Echevarria:2020wct,Qian:2021jxp,Zache:2023cfj}. The
distinction between such a construction and the quasi-distribution approach is important,
however, because the strict infinite-boost limit is singular in a regulated Hamiltonian
theory. Under an increasingly large boost, a spatial equal-time separation is squeezed toward a
light-like one. At the same time, the longitudinal zero-mode region becomes tied to
arbitrarily large light-front energies, and light-like Wilson lines can develop rapidity
singularities that are not regulated by dimensional regularization alone. These effects
are intrinsically longitudinal and therefore do not disappear simply by going to
$1+1$ dimensions. The light-front limit should consequently be regarded as a critical
limit of the boosted equal-time theory rather than as an ordinary change of frame. In
particular, taking the infinite-momentum limit at fixed ultraviolet regulator need not be
equivalent to first defining and renormalizing the finite-momentum theory and only then
approaching the light front.

The quasi-distribution construction implements the latter ordering. One works at a large
but finite physical momentum, schematically in the window $\Lambda_{\rm had}\ll P_z\ll\Lambda_{\rm UV},$ measures equal-time spatial correlations, and approaches the light-front observable only
after the finite-momentum theory has been defined. In this sense the large-momentum
construction is not merely a device for making light-cone operators accessible to
Euclidean lattice calculations. In a Hamiltonian formulation it provides a physical
prescription for connecting a finite-resolution hadron to its partonic description while
remaining away from the critical light-front point. This finite-boost perspective
underlies the hadron-parton connection emphasized in
Refs.~\cite{Ji:2013dva,Shuryak:2026pqt} and is the principle we adopt here.

The situation in $\mathrm{QCD}_2$ is nevertheless considerably cleaner than in
$3+1$-dimensional QCD. There are no transverse gauge degrees of freedom, the gauge field
can be eliminated exactly by Gauss's law, and the theory is super-renormalizable. The
logarithmic perturbative evolution and matching structure characteristic of
four-dimensional parton distributions is therefore absent. This simplification should
not, however, be confused with the absence of singular light-front kinematics. The
longitudinal contraction under an infinite boost, the zero-mode sector, and the potential
rapidity sensitivity of light-like Wilson lines remain in $1+1$ dimensions. An alternative construction based on equal-time evolution
with path-dependent Hamiltonians implementing a staircase
Wilson line has been explored in the Schwinger
model at weak coupling~\cite{Banuls:2025wiq}. The recovery of boost invariance
in the continuum limit and the role of light-cone zero modes
are of particular interest. The importance of the ungauged string
in the invariant fermion correlator has  been studied
analytically in the Schwinger model~\cite{Steele:1994gf}.

We deliberately retain the finite-boost quasi-distribution formulation because it tests the principle that extends to QCD in $3+1$ dimensions: prepare a hadron at a large but finite momentum,
measure its equal-time spatial correlations directly in Minkowski signature, and recover
its light-front structure through a controlled large-momentum limit. In
$\mathrm{QCD}_2$ this strategy can be isolated from the additional renormalization and
perturbative matching complications of four dimensions, while its finite-boost content
can be tested nonperturbatively with tensor networks. Since the theory is
super-renormalizable, the quasi-to-light-cone systematics is entirely power-like rather
than being accompanied by the perturbative evolution and matching kernel of QCD in
$3+1$ dimensions.

This program has already been carried through for mesons in the massive
Schwinger model, both for the quasi-PDF~\cite{Grieninger:2024cdl}
and the quasi-generalized parton distribution
(GPD)~\cite{Grieninger:2025mbm}, as well as for quasi-fragmentation
functions~\cite{Grieninger:2024axp}. In the 't~Hooft model of
large-$\Nc$ $\mathrm{QCD}_2$, quasi-PDFs, quasi-distribution
amplitudes and quasi-GPDs of mesons have been compared with their
light-cone counterparts in a Hamiltonian
approach~\cite{Jia:2018qee,Jia:2024atq}.
On the infinite Hamiltonian lattice~\cite{Dempsey:2025wia},
parton distributions and gravitational form factors of
Schwinger-model hadrons at definite momentum have recently been
obtained with tensor networks~\cite{Dempsey:2026xtf}.
Complementary studies in the massive Schwinger model 
have addressed string dynamics~\cite{Hebenstreit:2013baa,Pichler:2015yqa,Buyens:2015tea,Lee:2023urk,Barata:2023jgd,Florio:2023dke,Farrell:2024mgu,Florio:2024aix,Ciavarella:2024lsp,Janik:2025bbz, Florio:2025hoc,Grieninger:2025rdi,Liu:2024lut,Grieninger:2026bdq,Janik:2026foi,Grieninger:2026fcr,Bauer:2026rvd,Dempsey:2026yut}. Tensor network studies of string dynamics have also been extended
to Abelian and non-Abelian lattice gauge theories in $2+1$
dimensions~~\cite{Kuhn:2015zqa,Crippa:2024hso,Cobos:2025krn,Cochran:2024rwe,Ciavarella:2025bsg,Borla:2025gfs,Tian:2025mbv,
Cataldi:2025cyo,Li:2025sgo,Xu:2025abo,Cao:2026qky,Gupta:2026tcg,Ciavarella:2026tau}.

The baryon sector provides a substantially richer testing ground. It gives access not only to the forward and off-forward bilocal correlators
underlying the quasi-PDF and quasi-GPD, but also to the trilinear amplitude underlying the
baryon light-cone wavefunction (LCWF). All of these quantities can be constructed from
equal-time matrix elements between momentum eigenstates of the same Hamiltonian. We solve the
theory with matrix product states (MPS) on a translationally invariant lattice, where the baryon is
a quasiparticle excitation with exact lattice momentum.

The continuum masses of the lightest meson, the baryon, and the second meson interpolate between
the sine-Gordon description at small quark mass and the heavy-quark limit, and they agree with
discretized light-cone quantization (DLCQ)~\cite{Hornbostel:1988fb}. The quasi-PDF satisfies
the momentum sum rule without imposing it, since the parton momenta add up to the momentum of the
eigenstate, and contracts toward the light-cone support with increasing momentum. The gravitational
form factor obtained from the quasi-GPD falls more slowly with the momentum transfer than the charge
form factor, while the real part of the
quasi-LCWF peaks at equal momentum fractions.

In this manuscript, we extend this program to the baryon sector. In Sec.~\ref{sec:lattice} we
formulate the $\Nc=3$ baryon sector of $\mathrm{QCD}_2$ with the gauge-eliminated Kogut-Susskind
Hamiltonian. In Sec.~\ref{sec:imps} we impose the color-singlet constraint as an exact quantum
number of an $SU(3)$-symmetric tensor network and construct the vacuum and the baryon on the
translationally invariant lattice, while the finite open lattice, with its boost generator,
moving-frame Hamiltonian and boosted-state preparation, is described in
Appendix~\ref{app:finite}. The local site basis used there also provides a qudit encoding for quantum simulation. Section~\ref{sec:itd} defines the quasi-PDF, quasi-GPD and quasi-LCWF
in terms of equal-time bilocal and trilinear correlators, with the unstaggering of the sublattice
channels into Dirac structures derived in Appendix~\ref{app:unstagger}. The spectrum and the
baryon quasi-distributions are presented in Sec.~\ref{sec:spectrum} and Secs.~\ref{sec:quasi-pdf-results}--\ref{sec:quasi-lcwf-results}, respectively, and the extrapolations in bond
dimension and lattice spacing are described in Appendix~\ref{app:convergence}. As reference, the heavy-quark
limit of the baryon is derived in Appendix~\ref{app:heavy}, the valence light-cone equation of the
baryon is solved in Appendix~\ref{app:valence}, and the meson quasi-distributions are discussed in
Appendix~\ref{app:meson}.

\section{Two-Dimensional QCD on the Lattice}
\label{sec:lattice}

In $1+1$ dimensions, the gauge field carries no propagating degrees of freedom. Starting from the
$SU(3)$ Kogut-Susskind Hamiltonian~\cite{Kogut:1974ag} on an open lattice, the gauge field can be removed by fixing axial gauge and imposing Gauss's law, which turns $\mathrm{QCD}_2$ into a purely fermionic problem with long-range
Coulomb interactions. The resulting theory retains key features of QCD in $3+1$ dimensions, while keeping computations tractable and providing a testbed for simulations of hadronic structure. Baryons are identified as the lowest energy states in the color-singlet sector. Using an anti-symmetrized product of three differently colored quark states as the initial state, optimization of the symmetry preserving MPS of Sec.~\ref{sec:imps} yields a state with $N_B=1$ by construction, while at the same time adding higher Fock components.

We consider one flavor of staggered fermions~\cite{Banks:1975gq,Susskind:1976jm} on a lattice
with spacing $a$ and sites labeled by $n$. Site parity plays the role of the Dirac index, so
that odd sites support quarks and even sites antiquarks. Before
eliminating the gauge field, we write the Hamiltonian in the convention with real hopping as
\begin{equation}
    H_{\mathrm{QCD}_2}=H_{\rm kin}+H_m+H_E \,.
\end{equation}
Here the kinetic, mass, and electric terms are given by
\begin{align}
H_{\rm kin}&=\frac{1}{2a}\sum_{n}\sum_{c,c'=1}^{3}
\qty(\psi^\dagger_{n,c}\,U^{cc'}_{n,n+1}\,\psi_{n+1,c'}+\text{h.c.}),
\label{eq:Hkin}\\
H_m&=m\sum_{n}(-1)^{n-1}\sum_{c}\psi^\dagger_{n,c}\psi_{n,c},
\label{eq:Hmass0}\\
H_E&=\frac{g^2a}{2}\sum_{n}\sum_{A=1}^{8}E^A_nE^A_n ,
\label{eq:HE}
\end{align}
respectively. On a finite lattice $n=1,\dots,N$ with open boundaries, axial gauge together with Gauss's law sets
every spatial link to the identity and leaves a fermionic Hamiltonian with nonlocal Coulomb
interactions~\cite{Farrell:2022wyt}
\begin{equation}
H_{\mathrm{QCD}_2}=H_{\rm hop}+H_m+H_C ,
\label{eq:qcd2ham}
\end{equation}
where
\begin{align}
H_{\rm hop}&=\frac{1}{2a}\sum_{n=1}^{N-1}\sum_{c}
\qty(\psi^\dagger_{n,c}\psi_{n+1,c}+\psi^\dagger_{n+1,c}\psi_{n,c}),
\label{eq:qcdhop}\\
H_m&=m\sum_{n=1}^{N}(-1)^{n-1}\sum_{c}\hat n_{n,c},
\qquad \hat n_{n,c}=\psi^\dagger_{n,c}\psi_{n,c},
\label{eq:qcdmass}\\
H_C&=\frac{g^2a}{2}\sum_{n=1}^{N-1}\sum_{A=1}^{8}
\mathcal E^A_n\,\mathcal E^A_n ,
\qquad
\mathcal E^A_n\equiv\sum_{n'=1}^{n}Q^A_{n'} ,
\label{eq:qcdcoul}
\end{align}
and the local color charge at site $n$ is
\begin{equation}
Q^A_n=\sum_{c,c'}\psi^\dagger_{n,c}\,(T^A)_{cc'}\,\psi_{n,c'} ,
\qquad T^A=\lambda^A/2 .
\label{eq:localcharge}
\end{equation}
Here, $\lambda^A$ are the Gell-Mann matrices. Eq.~\eqref{eq:qcdcoul} is the non-Abelian analog of the electric-field term of the Schwinger model, with the local Abelian string replaced by the cumulative chromoelectric flux $\mathcal E^A_n$ of the eight color charges. Since the flux on link $n$ is the total charge to its left, the interaction is long ranged. In this form, the Hamiltonian breaks translational invariance, which we restore in the following.

Writing the Coulomb weight of a charge pair as $N-\max(n,n')=(N-(n+n')/2)-\abs{n-n'}/2$, every
term in the first parenthesis ends on the total charge $Q^A_{\rm tot}=\sum_nQ^A_n$, which annihilates
a color singlet. In the singlet sector Eq.~\eqref{eq:qcdcoul} is thus equivalent to the linear
potential
\begin{equation}
H_C\big|_{\rm singlet}=-\frac{g^2a}{2}\sum_{n<n'}(n'-n)\sum_{A=1}^{8}Q^A_nQ^A_{n'} ,
\label{eq:coulsinglet}
\end{equation}
which no longer refers to the boundary, is invariant under lattice translations, and which we
will use on the translationally invariant lattice discussed in Sec.~\ref{sec:imps}. Note that the nearest-neighbor hopping term can be written in two equivalent forms
\begin{equation}
\begin{split}
H_{\rm hop}&=\frac{1}{2a}\sum_n\qty(\psi^\dagger_n\psi_{n+1}+\text{h.c.})\\
&=\frac{1}{2a}\sum_n\qty(i\,\psi^\dagger_n\psi_{n+1}+\text{h.c.}) ,
\end{split}
\end{equation}
related by the site-dependent unitary transformation $\psi_n\to e^{i\pi n/2}\psi_n=i^{\,n}\psi_n$,
under which $\psi^\dagger_n\psi_{n+1}\to i\,\psi^\dagger_n\psi_{n+1}$ and the symmetric
combination turns into the antisymmetric one. We use the symmetric (cosine) convention
throughout. The momentum operator connects sites of the same sublattice, where the redefinition
contributes the phase $i^{-n}i^{\,n+2}=-1$, so that it changes sign between the two
conventions. In the symmetric convention it reads
\begin{equation}
P_z=+\frac{i}{4a}\sum_{n}\sum_c
\qty(\psi^\dagger_{n,c}\psi_{n+2,c}-\psi^\dagger_{n+2,c}\psi_{n,c}) ,
\label{eq:Pz}
\end{equation}
so that a hadron moving toward positive $z$ has $P_z>0$.

The physical baryon sector is defined by vanishing total color charge together with unit baryon number
\begin{equation}
\begin{gathered}
Q^A_{\rm tot}\ket{\Psi}=0,
\qquad
B\ket{\Psi}=\ket{\Psi},\\
B=\frac{1}{\Nc}\sum_{n,c}\qty(\hat n_{n,c}-\bar n_{n,c}) ,
\end{gathered}
\label{eq:physsector}
\end{equation}
where $\bar n_{n,c}$ is the Dirac-sea occupation of the staggered vacuum, subtracted such
that $B$ counts physical baryons. A gauge-invariant baryon creation operator is the
color-antisymmetric combination of three quark fields connected by Wilson lines
\begin{equation}
\begin{aligned}
&B^\dagger(n_1,n_2,n_3)=\varepsilon_{c_1c_2c_3}\,
\psi^\dagger_{n_1,c_1}W(n_1,n_0)\\
&\quad\times\psi^\dagger_{n_2,c_2}W(n_2,n_0)\,
\psi^\dagger_{n_3,c_3}W(n_3,n_0) .
\end{aligned}
\label{eq:seed}
\end{equation}
In the gauge-eliminated formulation the Wilson lines are absorbed into $H_C$, and the valence
component of the baryon state is
\begin{equation}
\begin{split}
\ket{B_0}\propto{}&\sum_{n_1,n_2,n_3}\Phi(n_1,n_2,n_3)\,\varepsilon_{c_1c_2c_3}\\
&\times\psi^\dagger_{n_1,c_1}\psi^\dagger_{n_2,c_2}\psi^\dagger_{n_3,c_3}\ket{\Omega_0},
\end{split}
\label{eq:baryonstate}
\end{equation}
where $\ket{\Omega_0}$ is the staggered vacuum. Note that the corresponding eigenstate obtained numerically in Sec.~\ref{sec:imps} also contains sea-pair components, which is reflected in the quasi-PDF results in Sec.~\ref{sec:quasi-pdf-results}.

\section{Baryons on the Infinite Lattice}
\label{sec:imps}

Rather than imposing the two conditions of Eq.~\eqref{eq:physsector} variationally, we can impose them exactly by working with matrix product states that carry the corresponding symmetries on
their virtual indices. For a globally invariant
MPS every Schmidt state carries definite quantum numbers under the conserved symmetries, so that the
virtual index decomposes into symmetry sectors and a truncation of the bond dimension removes
complete multiplets without generating spurious charges. The MPS used in this work carry $SU(3)$
color, the $U(1)$ quark number and fermion parity on their virtual indices, so that the baryon is a
color singlet with unit baryon number at any bond dimension.\footnote{In the Hamiltonian framework, baryons have also been studied in $\mathbb{Z}_3$ gauge theory with three flavors~\cite{Florio:2023kel}.}

Such an implementation requires the full non-Abelian symmetry, since conserving only the
occupation numbers $N_r$, $N_g$ and $N_b$ of the three colors, i.e.\ the $U(1)^3$ generated by
baryon number together with the diagonal generators $T^3$ and $T^8$, does not uniquely determine the
$SU(3)$ representation of a state. For three quarks, which transform in the product of three
fundamental representations, this product decomposes into a singlet, two octets and a decuplet according to
$\mathbf3\otimes\mathbf3\otimes\mathbf3=\mathbf1\oplus\mathbf8\oplus\mathbf8\oplus\mathbf{10}$.
The six states with one quark of each color, all of which have $T^3=T^8=0$, therefore contain
not only the color singlet but also two states from each of the octets and one from the decuplet.
Because the Hamiltonian commutes with the total color charge $Q^A_{\rm tot}$, these
representations are separate eigenstates, and on an open lattice a non-singlet state can lie
below the singlet, so that an ansatz which respects only
the $U(1)^3$ symmetry has to be supplemented by an explicit singlet condition. In the
finite-lattice calculations of Appendix~\ref{app:finite} we impose this condition through a
penalty on the quadratic Casimir of the total color charge for the mesons, and for the baryon
through a color-singlet initial state, which the Hamiltonian does not mix with the other
representations.

Besides these quantum numbers, quasi-distributions require a baryon of definite and nonzero
momentum. On a finite open lattice
the boundaries break translation invariance, so that neither the momentum nor the boost
generator corresponds to an exact symmetry and boosted states have to be prepared variationally
or by real-time evolution, see Appendix~\ref{app:finite}. Moreover, the lowest baryon state of the
open lattice is bound to the boundary and lies below the bulk mass. Both problems are
avoided on the infinite, translationally invariant lattice, where the baryon is an exact momentum
eigenstate and the bulk excitation is obtained without boundary effects.

The vacuum is a uniform matrix product state on the two-site unit cell, with left- and
right-orthonormal tensors $A_L$ and $A_R$~\cite{Vanderstraeten:2019voi}. It is optimized directly
in the thermodynamic limit by infinite density-matrix renormalization group (iDMRG)
sweeps~\cite{McCulloch:2008aun}, followed by the variational uniform matrix product state
algorithm (VUMPS)~\cite{Zauner-Stauber:2017eqw}, with the Hamiltonian in Eqs.~\eqref{eq:qcdhop}, \eqref{eq:qcdmass} and \eqref{eq:coulsinglet}. The tensors carry
fermion parity, the $U(1)$ quark number and $SU(3)$ color, and the bond dimension $D$ is the
total dimension of the virtual space, in which each retained multiplet is weighted by the
dimension of its $SU(3)$ representation. The vacuum and the quasiparticle excitations below are
computed with {\tt MPSKit}~\cite{https://doi.org/10.5281/zenodo.10654900} and built on the symmetric tensors of
{\tt TensorKit}~\cite{Devos:2025yoj}.

A hadron is a quasiparticle excitation of this vacuum~\cite{Haegeman:2011lcd,Haegeman:2013vud}
\begin{equation}
\begin{gathered}
\ket{\Phi_k}=\sum_n e^{ikn}\ket{\cdots A_LA_L\,B_n\,A_RA_R\cdots} ,\\
k=k_0+aP_z ,
\end{gathered}
\label{eq:qpansatz}
\end{equation}
where $B_n$ is the excitation tensor on the sublattice of site $n$ and $P_z$ the momentum, which is
defined modulo $\pi/a$ since the unit cell has two sites. In the symmetric convention a quark at
rest carries the lattice momentum $\pi/2$ per site (Appendix~\ref{app:unstagger}), so that the band
of a sector with odd quark number has its minimum at $k=\pi/2$. The offset is therefore
$k_0=\pi/2$ for the baryon and $k_0=0$ for the mesons. For each momentum and symmetry sector, a
linear eigenvalue problem in the tangent space determines $B$ and the excitation energy $E(P_z)$
above the vacuum. The baryon is the lowest color singlet state with quark number $\Nc$, with mass
$M_B=E(0)$, while the lightest meson, of mass $M_1$, and the second meson, of mass
$M_2$, are the two lowest singlets with vacuum quantum numbers. On a discretized lattice, Eq.~\eqref{eq:Pz} equals this momentum up to corrections of order
$(aP_z)^2$. The momentum is bounded by the Brillouin-zone edge $\abs{P_z}\le\pi/(2a)$, and since the
lattice dispersion $E(P_z)$ departs from $\sqrt{M_B^2+P_z^2}$ well before that edge, we use only
momenta at which the two agree up to lattice corrections.

Off-forward matrix elements are obtained from two quasiparticle states at the momenta
$P_z$ and $P'_z$. Since bra and ket follow
from separate eigenvalue problems, their relative phase is arbitrary and is fixed by the
conventions of the next section, where we define the pertinent quasi-distribution operators.

\section{Equal-Time Correlators and Quasi-Distributions}
\label{sec:itd}

In this section, we construct the quasi-distributions from equal-time matrix elements between the
momentum eigenstates of Sec.~\ref{sec:imps}. The quasi-PDF and the quasi-GPD share one bilocal
operator and differ only in the external states, while for the quasi-LCWF the bilocal is replaced
by a trilinear quark operator with the vacuum as second external state.

The two bilocal observables use the equal-time, color-summed one-body matrix element between
hadron states
\begin{equation}
G(n_1,n_2)
=
\matrixel{B'}{\sum_c\psi^\dagger_{n_1,c}\psi_{n_2,c}}{B}_{\conn} ,
\label{eq:Gmatrix}
\end{equation}
where the subscript indicates that the vacuum contribution has been subtracted. In the reduced
axial-gauge representation of Eq.~\eqref{eq:qcd2ham} the spatial links on a time slice are unity,
so that the straight Wilson line of the gauge-invariant bilocal drops out and the bilocal is
represented by a bare bilinear. After the sublattice projection and continuum normalization, this
corresponds to
\begin{equation}
\sum_c\psi^\dagger_{n,c}\psi_{n+s,c}
\;\longleftrightarrow\;
\bar\psi(0)\,\Gamma\,W(0,z)\,\psi(z) ,
\quad
z=as ,
\label{eq:wilsontrivial}
\end{equation}
whose Dirac structure $\Gamma$ is determined by the sublattice parities of the two endpoints, as
derived in Appendix~\ref{app:unstagger}.

The bilocal quark operator carries two position arguments, which we replace by the center and separation of the correlator
\begin{equation}
X=\tfrac12(n_1+n_2) ,
\quad
s=n_2-n_1 ,
\quad
y=aX ,
\quad
z=as ,
\label{eq:wigner}
\end{equation}
and which are conjugate to the spatial momentum transfer $\Delta_z=P'_z-P_z$ and to the parton momentum $xP_z$, respectively. Note that $X$ is half-integer for odd $s$. Owing to translation invariance by one unit cell,
the matrix element between momentum eigenstates depends on the center only through the phase
$e^{-i\Delta_zy}$. Removing this phase and normalizing each external state to one, we define
the reduced bilocal
\begin{equation}
S(s,\Delta_z)
=
\frac{1}{2a\sqrt{E'E}}\;
e^{+i\Delta_zy}\,
G(X-\tfrac s2,X+\tfrac s2) ,
\label{eq:centersum}
\end{equation}
with $G$ evaluated between covariantly normalized states and averaged over the two
sublattices of $X$. The sign $(-1)^{s/2}$ in Eqs.~\eqref{eq:masterpdf} and \eqref{eq:master2d} removes the staggered
phase $i^{\,s}$ discussed in Appendix~\ref{app:unstagger}, while the restriction to even separations selects the $\gamma^0$ structure.
We have also evaluated the $\gamma^1$ structure, which is carried by the odd separations, and
assessed its convergence in the same way. Since only the $\gamma^0$ structure is normalized by the
conserved charge of Eq.~\eqref{eq:chargeanchor}, we show results for $\gamma^0$ throughout.

Sampling the equal-time spatial correlators only at multiples of the lattice spacing makes their
Fourier transform periodic in $x$. The $\gamma^0$ channel lives on the separation grid of step
$2a$, so $\tilde q$ is periodic in $x$ with period $2x_N$ and is evaluated in the Nyquist window
\begin{equation}
\abs{x}
\le
x_N
=
\frac{\pi}{2aP_z} ,
\label{eq:nyquistzone}
\end{equation}
with $\bar P_z=\tfrac12(P'_z+P_z)$ in place of $P_z$ for the quasi-GPD. The window narrows as $P_z$ grows and shrinks to the canonical
light-cone support $\abs{x}\le1$ at the Brillouin-zone edge $P_z=\pi/(2a)$.

\subsection{Quasi-PDF}
\label{sec:quasi-pdf-definition}

We use covariantly normalized continuum states, $\braket{P'_z}{P_z}=2E\,(2\pi)\delta(P_z-P'_z)$, and
divide their forward matrix elements by $2E$. For a spatial separation $z$ the reduced
Ioffe-time matrix element~\cite{Braun:1994jq,Radyushkin:2017cyf,Orginos:2017kos,Radyushkin:2018nbf} is
\begin{equation}
\begin{gathered}
\mathcal M_\Gamma(\nu,z^2)
=
\frac{\matrixel{P_z}{\bar\psi(0)\Gamma W(0,z)\psi(z)}{P_z}_\conn}{2E} ,\\
\nu=P_zz ,
\end{gathered}
\label{eq:itdcont}
\end{equation}
with $P_z>0$ the momentum of Eq.~\eqref{eq:qpansatz}.
The quasi-PDF is reconstructed from this object via
\begin{equation}
\tilde q_\Gamma(x,P_z)
=
\frac{1}{2\pi}
\int\dd\nu\,
e^{-i\nu x}\,
\mathcal M_\Gamma(\nu,z^2)
\Big|_{z=\nu/P_z} ,
\label{eq:qfromitd}
\end{equation}
where $x$ corresponds to the momentum fraction of the baryon carried by the struck parton.
Hermiticity gives $\mathcal M(-\nu,z^2)=\mathcal M(\nu,z^2)^*$, so that $\Re\mathcal M$
encodes the $x$-even part of $\tilde q_\Gamma$ and $\Im\mathcal M$ the $x$-odd part. At fixed $\nu$ the
limit $P_z\to\infty$ also takes $z^2=\nu^2/P_z^2\to0$, and the quasi-distribution approaches the
corresponding light-cone distribution~\cite{Ji:2013dva}. Since $\mathrm{QCD}_2$ is
super-renormalizable, no perturbative evolution or matching kernel is required, and the
finite-momentum dependence consists of power corrections set by the hadron mass and the
interactions.

On the lattice, the quasi-PDF is the transform of $S(s,0)$ over even separations
\begin{equation}
\tilde q(x)
=
\frac{aP_z}{\pi}
\sum_{s\ {\rm even}}
(-1)^{s/2}\,
e^{-ixP_zas}\,
S(s,0) .
\label{eq:masterpdf}
\end{equation}
In the forward case, the operator at vanishing separation ($s=0$) corresponds to the conserved charge of the baryon
\begin{equation}
S(0,0)=\Nc ,
\label{eq:chargeanchor}
\end{equation}
so that the fermion-number sum rule $\int_{-x_N}^{x_N}\tilde q\,\dd x=\Nc$, with $x_N=\pi/(2aP_z)$ the Nyquist bound of Eq.~\eqref{eq:nyquistzone} holds identically. We can infer additional information from the quasi-PDF via its Mellin moments
\begin{equation}
    \int_{-x_N}^{x_N}x^{n-1}\tilde q\,\dd x .
\end{equation}
In particular, the second moment $n=2$ gives the momentum sum rule
\begin{equation}
\int_{-x_N}^{x_N}\dd x\,x\,\tilde q(x)=1,
\label{eq:momsumrule}
\end{equation}
since in two dimensions the gluons carry none of the baryon's momentum.
For $x>0$ the quark and antiquark quasi-distributions are given by $\tilde q(x)$ and $-\tilde q(-x)$, and the combinations
\begin{equation}
\tilde q^{(-)}(x)=\tilde q(x)+\tilde q(-x) ,
\qquad
\tilde q^{(+)}(x)=\tilde q(x)-\tilde q(-x)
\label{eq:cparity}
\end{equation}
are the non-singlet (valence) and singlet distributions. We define the moments of the baryon
quasi-PDF as
\begin{equation}
\expval{x^{n-1}}=\frac{1}{\Nc}\int_{-x_N}^{x_N}x^{n-1}\,\tilde q\,\dd x ,
\label{eq:moments}
\end{equation}
so that $\expval{x}=1/\Nc$ when the momentum sum rule holds.

\subsection{Quasi-GPD}
\label{sec:quasi-gpd-definition}

Similarly, the quasi-GPD~\cite{Ji:2015qla} is given by the transform over even separations
\begin{equation}
\tilde H(x,\xi,t)
=
\frac{a\bar P_z}{\pi}
\sum_{s\ {\rm even}}
(-1)^{s/2}\,
e^{-ix\bar P_z as}\,
S(s,\Delta_z) .
\label{eq:master2d}
\end{equation}
With baryons of different momenta in the two external states, the $s=0$ term becomes the charge form factor. With the on-shell
momenta $P^\mu=(E,P_z)$ and $P'^\mu=(E',P'_z)$, the momentum transfer $\Delta=P'-P$, the average
momentum $\bar P=\tfrac12(P'+P)$ and the light-cone components $P^+=E+P_z$ and $P^-=E-P_z$, the light-cone
skewness is
\begin{equation}
\xi
=
\frac{\Delta^+}{2\bar P^+}
=
\frac{P'^+-P^+}{P'^++P^+} ,
\label{eq:xilc}
\end{equation}
while the quantity carried by an equal-time measurement is the ratio of spatial momenta
\begin{equation}
\xi_z
=
\frac{\Delta_z}{2\bar P_z}
=
\frac{\bar E}{\bar P_z}\,\xi
\;\to\;
\xi
\label{eq:xiz}
\end{equation}
for $\bar P_z\gg M$, with $M$ the hadron mass and $\bar E=\tfrac12(E'+E)$. Since the
Brillouin-zone edge bounds $P_z$ at fixed lattice spacing, the large-momentum limit, in which
$\tilde q_\Gamma\to q$ (Sec.~\ref{sec:quasi-pdf-definition}) and $\xi_z\to\xi$, has to follow the continuum limit. In the absence of
transverse momentum the Mandelstam invariant $t=\Delta^2=(E'-E)^2-(P'_z-P_z)^2$ is fixed completely
by $\xi$ and the hadron mass
\begin{equation}
t=-\frac{4M^2\xi^2}{1-\xi^2} ,
\label{eq:tlock}
\end{equation}
which corresponds to the kinematical minimum of $\abs{t}$ in higher dimensions. Since each
external state is normalized to one, the matrix element of a vector component carries the factor $r=\bar E/\sqrt{E'E}$
relative to its covariant form. The first moment of the quasi-GPD defines the charge form factor
of the quark-number current
\begin{equation}
F(t)=\frac1r\int_{-x_N}^{x_N}\tilde H\,\dd x=\frac{S(0,\Delta_z)}{r} ,
\label{eq:formfactor}
\end{equation}
with $F(0)=\Nc$ by Eq.~\eqref{eq:chargeanchor} and the second moment of the quasi-GPD yields the gravitational form factor
\begin{equation}
A(t)=\frac1r\int_{-x_N}^{x_N}x\,\tilde H\,\dd x ,
\label{eq:gravff}
\end{equation}
which at $t=0$ reduces to the corresponding moment of the quasi-PDF, so that $A(0)=1$ follows from the
momentum sum rule Eq.~\eqref{eq:momsumrule}. In $1+1$ dimensions the conserved
energy-momentum tensor between states of equal mass has a single form factor, which combines the
form factors $A$ and $D$ of $3+1$ dimensions. We fix the relative phase of the separately obtained bra and ket by taking $S(0,\Delta_z)$ real and positive.

\subsection{Quasi-LCWF}
\label{sec:quasi-lcwf-definition}

Replacing the bilinear by the color-antisymmetric three-quark operator and the final hadron state
by the vacuum gives the trilinear amplitude, the baryonic analog of the vacuum-to-hadron matrix
elements that define quasi-distribution amplitudes in the large-momentum
approach~\cite{Zhang:2017bzy,Deng:2023csv}. In a bilinear the staggered phases $i^{\,n}$ and
$(-i)^n$ combine into the separation phase $i^{\,s}$, but in a product of three fields they leave a
phase that oscillates with the position. Each quark field is therefore first projected on the good spinor component $\varphi_-$. On the
two-site cell starting at site $b$ the combination
\begin{equation}
R_c(b)=\tfrac12\,i^{\,b}\qty(\psi_{b,c}+i\,\psi_{b+1,c})
\label{eq:goodblock}
\end{equation}
equals $\varphi_{-,c}$ at the cell center $(b+\tfrac12)a$ up to a correction linear in $a$ and carries no staggered phase, while
the plain sum $\psi_{b,c}+\psi_{b+1,c}$ mixes $\varphi_+$ and $\varphi_-$ with equal weight and
with the opposite phases $i^{\,b}$ and $(-i)^b$ (see Appendix~\ref{app:unstagger}). With the staggered
trilinear operator
\begin{equation}
\mathcal T_B(b_1,b_2,b_3)=\varepsilon_{c_1c_2c_3}R_{c_1}(b_1)R_{c_2}(b_2)R_{c_3}(b_3),
\label{eq:TBlat}
\end{equation}
the amplitude of a baryon of momentum $P_z$ is
\begin{equation}
\begin{aligned}
&\mathcal A_B(n_2,n_3;P_z)=e^{-iaP_zb}\\
&\quad\times\matrixel{\Omega}{\mathcal T_B(b,b+n_2,b+n_3)}{B(P_z)} ,
\quad n_2,n_3\ \text{even} .
\end{aligned}
\label{eq:ABdisc}
\end{equation}
It is independent of the position $b$ of the first cell up to the sublattice of $b$
(see Appendix~\ref{app:convergence} for details), the phase $e^{-iaP_zb}$ playing the role of the center phase of
Eq.~\eqref{eq:centersum} at $\Delta_z=-P_z$. Unlike the bilocal operator, the
trilinear operator has two independent separations, so its Fourier transform to momentum fractions is two-dimensional
\begin{equation}
\begin{aligned}
&\tilde\phi_B(x_1,x_2,x_3)
=
\qty(\frac{aP_z}{\pi})^2
\sum_{n_2,n_3\ \text{even}}\\
&\quad\times e^{-iaP_z(x_2n_2+x_3n_3)}\,\frac{\mathcal A_B(n_2,n_3;P_z)}{\mathcal A_B(0,0;P_z)} ,\\
&\quad x_1=1-x_2-x_3 .
\end{aligned}
\label{eq:qLCWF-disc}
\end{equation}
Color antisymmetry makes
$\tilde\phi_B$ totally symmetric under permutations of the three fractions. As is the case for the quasi-PDF, at finite $P_z$ its support
extends beyond the two-simplex $x_i\ge0$, and in the light-cone limit $P_z\to\infty$ it contracts
to the simplex, where $\tilde\phi_B$ approaches the baryon light-cone wavefunction normalized to one.
We characterize it by its one-body projection
\begin{equation}
\tilde\phi_1(x)=\int_0^{1-x}\dd x_2\,\Re\tilde\phi_B(x,x_2,1-x-x_2) ,
\label{eq:lcwfmoments}
\end{equation}
and write $\int_\triangle=\int_{x_i\ge0}\dd x_2\,\dd x_3$ for the integral over the simplex.

\section{Numerical Results}
\label{sec:results}

In this section we present the mass spectrum and observables defined in Sec.~\ref{sec:itd}, measured using the quasiparticle states of Sec.~\ref{sec:imps} in units of $g=1$. For the spectrum the masses
at each lattice spacing are first extrapolated to infinite bond dimension and then to the continuum with
$M(a)=M(0)+c_1a+c_2a^2$. The quasi-distributions are obtained at $m/g=0.5$ and three lattice spacings, using the $\gamma^0$ structure for the bilocal and the good component of
Eq.~\eqref{eq:goodblock} for the trilinear operator. The extrapolations in $D$ and $a$ are described in
Appendix~\ref{app:convergence}. The corresponding meson quasi-distributions obtained with the same construction are collected in
Appendix~\ref{app:meson}.

\subsection{Spectrum}
\label{sec:spectrum}

\begin{figure*}[t]
\centering
\begin{subfigure}[b]{0.49\textwidth}
  \centering
  \includegraphics[width=\linewidth]{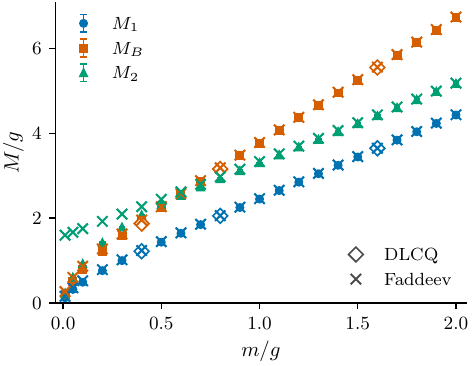}
  \caption{}
  \label{subfig:spectrum_masses}
\end{subfigure}
\hfill
\begin{subfigure}[b]{0.49\textwidth}
  \centering
  \includegraphics[width=\linewidth]{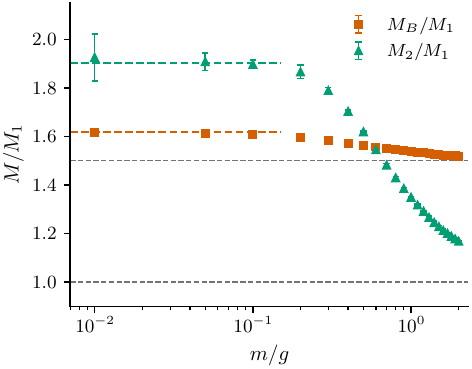}
  \caption{}
  \label{subfig:spectrum_ratios}
\end{subfigure}
\caption{Continuum hadron masses $M/g$ plotted against the quark mass $m/g$. (a) Lightest meson
$M_1$, baryon $M_B$ and second meson $M_2$, with the DLCQ masses of
Ref.~\cite{Hornbostel:1988fb} (open diamonds) and the valence masses from the light-cone
equations of Ref.~\cite{Zahed:2026tvg} (crosses). (b) Mass ratios $M_B/M_1$ (squares) and $M_2/M_1$ (triangles), with the heavy-quark
ratio $3/2$ and $M/M_1=1$ (long dashed lines) and the sine-Gordon values of $M_B/M_1$
and $M_2/M_1$ (short dashed lines at small $m/g$) on a logarithmic scale for $m/g$. Error bars combine the bond-dimension uncertainty, propagated through the continuum
fit, with the uncertainty of the fit form.}
\label{fig:spectrum}
\end{figure*}

Figure~\ref{fig:spectrum}(a) shows the continuum masses for the lightest meson ($M_1$), the first excited meson ($M_2$), and the baryon ($M_B$), respectively, which interpolate between two analytic limits. At small quark mass, bosonization maps
one-flavor $\mathrm{QCD}_2$ onto a sine-Gordon theory of the color-singlet
boson~\cite{Steinhardt:1980ry,Affleck:1985wa,Date:1986xe,Frishman:1992mr}. Restricted to this
boson, the mass term is a cosine of scaling dimension $1/\Nc$, so that the mass scale it generates
grows as $m^{1/(2-1/\Nc)}$ and all hadron masses scale as $m^{\Nc/(2\Nc-1)}$, i.e.\ as $m^{3/5}$
for $SU(3)$. The sine-Gordon coupling is $\nu_{\rm sG}=1/(2\Nc-1)$, and in the spectrum
$M_n=2M_B\sin(n\pi\nu_{\rm sG}/2)$ the baryon is the soliton and the mesons are the
breathers $n=1,2,\dots$, so that $M_B/M_1$ equals the golden ratio $(1+\sqrt5)/2$. Our masses at
$m/g\le0.1$ scale with the exponent $3/5$, and the ratio $M_2/M_1$ agrees with the breather ratio
$2\cos(\pi\nu_{\rm sG}/2)$ at every $m/g\le0.1$, Fig.~\ref{fig:spectrum}(b). The ratio $M_B/M_1$
lies below the golden ratio at $m/g=0.1$ and reaches it at $m/g=0.01$.

At large quark mass the hadrons are bound states of nonrelativistic valence quarks whose rest mass
dominates the binding energy, so that $M_1/m\to2$, $M_B/m\to3$ and $M_B/M_1\to3/2$
(Appendix~\ref{app:heavy}). As the quark mass grows, $M_B/M_1$ falls monotonically from the golden
ratio toward $3/2$, and from $m/g=0.7$ on the second meson is lighter than the baryon. At small
quark mass the gap closes and the correlation length of the vacuum grows, so that convergence
requires increasingly large bond dimensions.

The continuum meson and baryon masses agree with the DLCQ results of
Ref.~\cite{Hornbostel:1988fb} and lie below the masses obtained from the valence Faddeev
equations of Ref.~\cite{Zahed:2026tvg}, which restrict the meson to a quark-antiquark pair and the
baryon to three quarks and thus provide upper bounds on the full masses. We solved these
equations at every quark mass of Fig.~\ref{fig:spectrum}. The lattice masses lie below the valence
ones at every quark mass and approach them as the quark mass grows, where both tend to the
heavy-quark limit. For $M_2$ the gap grows much larger at small quark mass, since the light
second meson of the full theory has no counterpart in the valence meson equation. We refer the interested reader to Appendix~\ref{app:valence}, where we expand on this discussion using a Rayleigh-Ritz method.

\subsection{Quasi-PDF}
\label{sec:quasi-pdf-results}

At finite momentum, the baryon quasi-PDF
(Sec.~\ref{sec:quasi-pdf-definition}) has support outside
$\abs{x}\le1$, and its relation to the light-cone PDF involves
power corrections. The third moment, for instance, is the spatial
projection of a local tensor operator, whose trace terms and
higher-twist contributions enter in powers of $M_B^2/P_z^2$,
while no logarithmic matching is required since $g^2$ has
dimension two.

\begin{figure*}[t]
\centering
\begin{subfigure}[b]{0.49\textwidth}
  \centering
  \includegraphics[width=\linewidth]{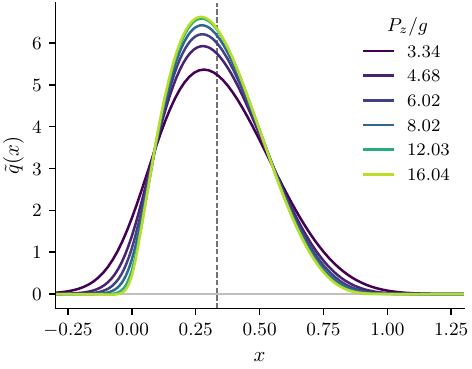}
  \caption{}
  \label{subfig:qpdf_chi}
\end{subfigure}
\hfill
\begin{subfigure}[b]{0.49\textwidth}
  \centering
  \includegraphics[width=\linewidth]{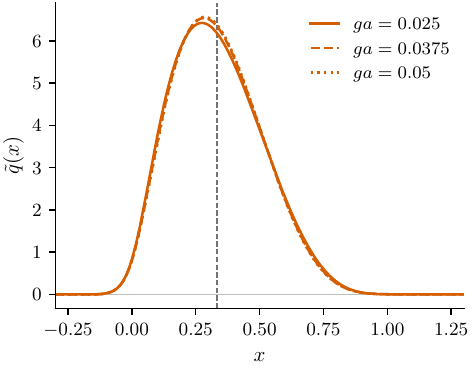}
  \caption{}
  \label{subfig:qpdf_a}
\end{subfigure}
\caption{Baryon quasi-PDF $\tilde q(x)$ at $m/g=0.5$ with
(a) $ga=0.025$ and increasing $P_z$, and (b) $P_z/g=8.02$
and $ga=0.025$, $0.0375$ and $0.05$. The dashed line denotes equal momentum sharing $x=1/3$.}
\label{fig:qpdf}
\end{figure*}

Figure~\ref{fig:qpdf}(a) shows the baryon quasi-PDF at $ga=0.025$
for momenta between $P_z/g=3.34$ and $16.04$. With increasing
momentum the distribution contracts toward the light-cone support
$\abs{x}\le1$, its antiquark part at $x<0$ and its tail beyond
$x=1$ are depleted, and the change between the two largest momenta is smaller than the
remaining dependence on the bond dimension.
While the fermion-number sum rule holds by construction, the
momentum sum rule, Eq.~\eqref{eq:momsumrule}, holds at every momentum, lattice spacing and
bond dimension, since the parton momenta of the transform add up to the momentum of the eigenstate
and the distribution vanishes at the edge of the Nyquist window. With $\expval{x}=1/3$ fixed by the
sum rule, the maximum lies below $x=1/3$ and is compensated by
the tail toward large $x$. As shown in Fig.~\ref{fig:qpdf}(b),
the quasi-PDF at $P_z/g=8.02$ agrees between the three lattice
spacings, and the remaining differences near the maximum are
of the size of its bond-dimension dependence discussed in
Appendix~\ref{app:convergence}.

The behavior toward the endpoints is characterized by fitting
the distribution in $0<x<1$ to the form
\(
    \tilde q(x)\sim x^\alpha(1-x)^\beta.
\)
At the largest momentum, smallest lattice spacing and largest
bond dimension, we find $\alpha=1.27$ and $\beta=3.47$,
which extrapolate to $\alpha=1.24$ and $\beta=3.28$ as
$P_z\to\infty$. These values are close to those obtained
from the valence light-front wavefunction in Appendix~\ref{app:valence},
$\alpha=1.39$ and $\beta=3.7$, with the simplex polynomial
expansion carried through $\Lambda=8$.

The asymmetry between the two endpoints can be understood
from the lowest-order baryon light-front wavefunction
$\Psi_B\sim(x_1x_2x_3)^\kappa$, for which
\begin{equation}
\begin{split}
    q_B(x)&\sim x^{2\kappa}\int_0^{1-x}dy\,
    y^{2\kappa}(1-x-y)^{2\kappa}\\
    &\sim x^{2\kappa}(1-x)^{4\kappa+1}.
\end{split}
\end{equation}
The resulting relation $\beta=2\alpha+1$ is approximately
borne out by both calculations, with the stronger suppression
at large $x$ reflecting the restricted longitudinal phase
space of the two spectator quarks. Interestingly, the
extrapolated exponent $\beta=3.28$ is close to the
Drell--Yan--West spectator counting expectation in four
dimensions, $\beta=2n_s-1=3$ for $n_s=2$
~\cite{Drell:1969km,West:1970av}. In two dimensions,
however, this power emerges from the longitudinal
light-front dynamics alone. The agreement between the
tensor-network and valence results suggests that the main
features of the endpoint behavior are already captured by
the three-quark light-front wavefunction.

\subsection{Quasi-GPD}
\label{sec:quasi-gpd-results}

\begin{figure}[t]
\centering
\includegraphics[width=\columnwidth]{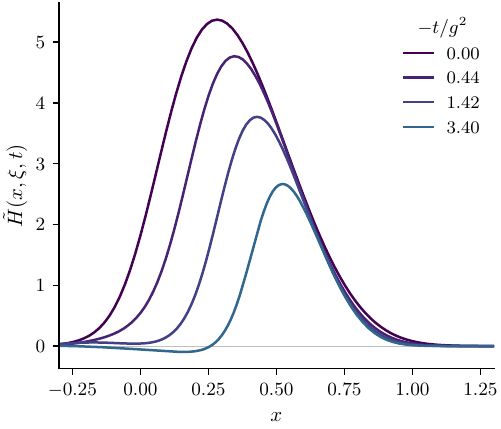}
\caption{Baryon quasi-GPD $\tilde H(x,\xi,t)$ at $m/g=0.5$ and $ga=0.025$ for an incoming baryon at
$P_z/g=3.34$ and outgoing baryons at $P'_z/g=3.34$, $4.68$, $6.02$ and $8.02$. The $t=0$ curve is the forward quasi-PDF of Fig.~\ref{fig:qpdf}.}
\label{fig:qgpd}
\end{figure}

\begin{figure*}[t]
\centering
\begin{subfigure}[b]{0.49\textwidth}
  \centering
  \includegraphics[width=\linewidth]{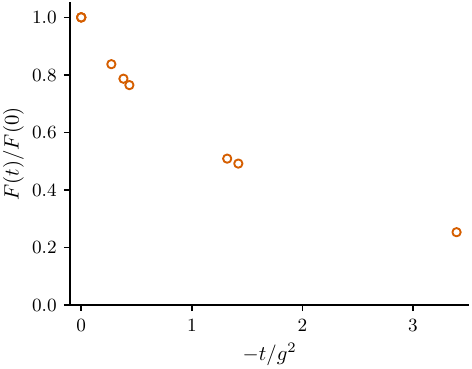}
  \caption{}
  \label{subfig:qgpd_F}
\end{subfigure}
\hfill
\begin{subfigure}[b]{0.49\textwidth}
  \centering
  \includegraphics[width=\linewidth]{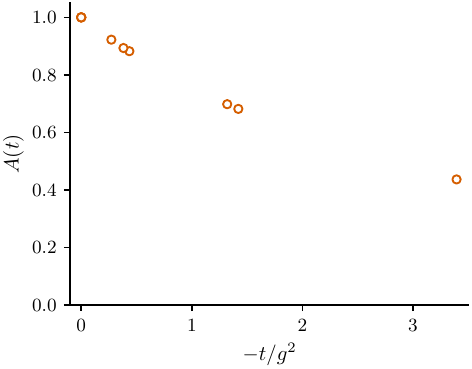}
  \caption{}
  \label{subfig:qgpd_A}
\end{subfigure}
\caption{Moments of the baryon quasi-GPD at $m/g=0.5$ and $ga=0.025$.
(a) Charge form factor $F(t)/F(0)$, Eq.~\eqref{eq:formfactor}. (b) Gravitational form factor
$A(t)$, Eq.~\eqref{eq:gravff}.}
\label{fig:qgpdmoments}
\end{figure*}

Figure~\ref{fig:qgpd} shows the quasi-GPD $\tilde H(x,\xi,t)$ of the baryon (Sec.~\ref{sec:quasi-gpd-definition}) from the forward limit to
finite momentum transfer, for a fixed incoming baryon and outgoing baryons of increasing
momentum. Since skewness and momentum transfer are fixed by Eq.~\eqref{eq:tlock} in $1+1$
dimensions, $-t$ and $\xi$ grow together along this sequence. The first moment is the matrix
element of the conserved quark-number current, so that after dividing out its kinematic factor, the charge form factor depends on $t$ alone and, in the continuum, does not depend on the momenta of
the two baryons. The second moment likewise yields the gravitational form factor at any momentum
(Sec.~\ref{sec:quasi-gpd-definition}), while from the third moment on the spatial projections
contain trace terms and higher-twist contributions that the factor $1/r$ does not remove. 
The charge and gravitational form factors of Eqs.~\eqref{eq:formfactor} and \eqref{eq:gravff},
obtained from the first and second moments of the quasi-GPD, are shown in Fig.~\ref{fig:qgpdmoments}, respectively. We show them at the finest spacing, $ga=0.025$ and discuss their convergence in the bond dimension in
Appendix~\ref{app:convergence}. The gravitational form factor falls more slowly with
$-t$ than the charge form factor, so that the energy distribution of the baryon is more compact in position space than its charge distribution. A separate measurement of the charge form factor in the Breit frame, as well as the quark stress form factor and the confining force are studied separately in
Ref.~\cite{Hechenberger:2026force}.

\subsection{Quasi-LCWF}
\label{sec:quasi-lcwf-results}

\begin{figure*}[t]
\centering
\begin{subfigure}[b]{0.49\textwidth}
  \centering
  \includegraphics[width=\linewidth]{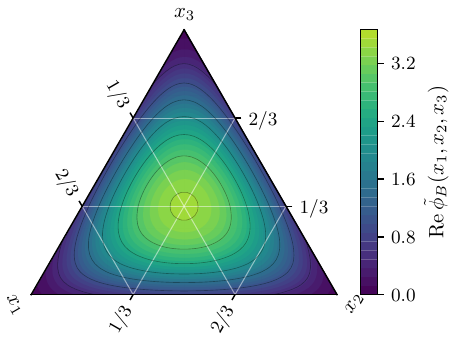}
  \caption{}
  \label{subfig:qlcwf_simplex}
\end{subfigure}
\hfill
\begin{subfigure}[b]{0.49\textwidth}
  \centering
  \includegraphics[width=\linewidth]{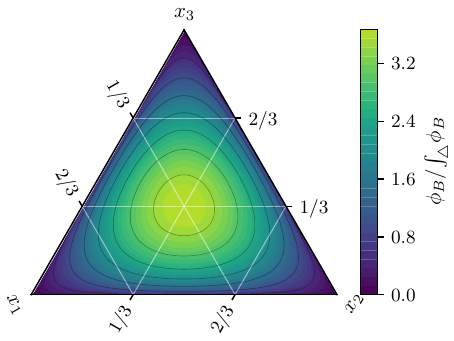}
  \caption{}
  \label{subfig:valence_simplex}
\end{subfigure}
\caption{Baryon light-cone amplitudes on the momentum-fraction simplex at $m/g=0.5$, on a common
color scale. (a) Real part of the quasi-LCWF $\Re\tilde\phi_B(x_1,x_2,1-x_1-x_2)$ at $P_z/g=8.02$, $ga=0.05$
and $D=6144$. (b) Normalized valence amplitude $\phi_B/\!\int_\triangle\phi_B$ from the Rayleigh-Ritz
solution of Eq.~\eqref{eq:master3fock} in the basis Eq.~\eqref{eq:ansatz} truncated at
$\Lambda=8$, with the exponent $\beta$ of Eq.~\eqref{eq:betaeq}.}
\label{fig:lcwf}
\end{figure*}

\begin{figure*}[t]
\centering
\begin{subfigure}[b]{0.49\textwidth}
  \centering
  \includegraphics[width=\linewidth]{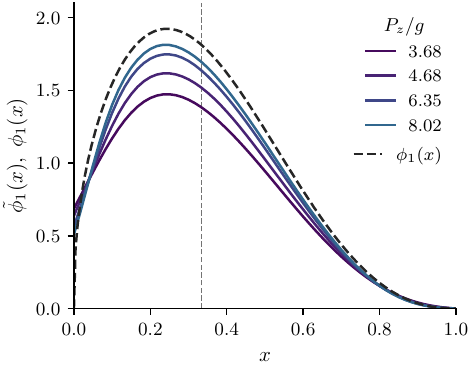}
  \caption{}
  \label{subfig:qlcwf_phi1}
\end{subfigure}
\hfill
\begin{subfigure}[b]{0.49\textwidth}
  \centering
  \includegraphics[width=\linewidth]{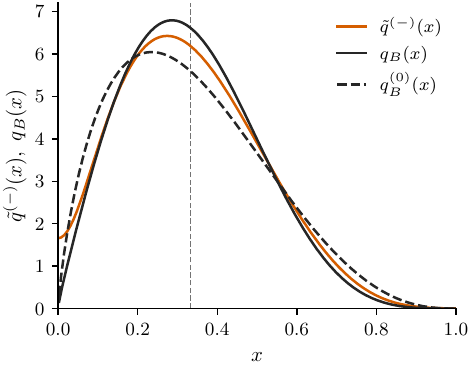}
  \caption{}
  \label{subfig:valence_qB}
\end{subfigure}
\caption{One-body projections of the amplitudes of Fig.~\ref{fig:lcwf} at $m/g=0.5$, with $x=1/3$
marked. (a) Projection $\tilde\phi_1(x)$ of the quasi-LCWF at $P_z/g=3.68$, $4.68$, $6.35$ and $8.02$ and
projection $\phi_1(x)$ of the valence amplitude, Eq.~\eqref{eq:valenceprojection} (dashed). (b)
Valence parton distribution $q_B(x)$ of Eq.~\eqref{eq:valencepdf} (black) and its lowest-order
approximation $q_B^{(0)}(x)$ of Eq.~\eqref{eq:qb0} (dashed), together with the non-singlet quasi-PDF
$\tilde q^{(-)}(x)$ of Eq.~\eqref{eq:cparity} at $ga=0.025$ and $P_z/g=8.02$.}
\label{fig:lcwfproj}
\end{figure*}

For the quasi-LCWF (Sec.~\ref{sec:quasi-lcwf-definition}) we measure the trilinear amplitude of Eq.~\eqref{eq:ABdisc} with the good
component, which dominates for a fast baryon moving toward positive momentum, and transform it
with Eq.~\eqref{eq:qLCWF-disc}. Since $\tilde\phi_B$ can be complex at finite momentum, we show its real
part, which at $P_z/g=8.02$ is displayed on the momentum-fraction simplex in Fig.~\ref{fig:lcwf}(a).
It is symmetric under quark exchange and peaks at $x_1=x_2=x_3=1/3$, where each quark carries one
third of the baryon momentum. As for the quasi-PDF, part of the quasi-LCWF lies outside the
light-cone support at finite momentum, so that the integral of $\Re\tilde\phi_B$ over the simplex grows
with $P_z$ and the one-body projection $\tilde\phi_1(x)$ of Eq.~\eqref{eq:lcwfmoments} is not normalized to one. In Fig.~\ref{fig:lcwfproj}(a) we show that $\tilde\phi_1$ becomes somewhat sharper with increasing $P_z$. 

For comparison, Fig.~\ref{fig:lcwf}(b) shows the light-cone wavefunction obtained from the
three-quark truncation of the light-front Hamiltonian at the same quark mass $m/g=0.5$, whose
light-cone equation and Rayleigh-Ritz solution are detailed in Appendix~\ref{app:valence}. On a
common color scale, the two amplitudes of Fig.~\ref{fig:lcwf} both peak
at the symmetric point $x_1=x_2=x_3=1/3$ and are depleted toward the edges of the simplex. A more
quantitative comparison follows from projecting the normalized valence amplitude onto one of the
momentum fractions
\begin{equation}
\begin{gathered}
\phi_1(x)=
{\cal N}_1^{-1}\int_0^{1-x}\dd x_2\,\phi_B(x,x_2,1-x-x_2),\\
{\cal N}_1=\int_\triangle\phi_B
\end{gathered}
\label{eq:valenceprojection}
\end{equation}
which is the light-cone counterpart of $\tilde\phi_1(x)$ in Eq.~\eqref{eq:lcwfmoments}. Since the
integral of $\Re\tilde\phi_B$ over the simplex approaches one only in the light-cone limit, the two
projections coincide only at large momentum. As shown in Fig.~\ref{fig:lcwfproj}(a), the one-body
projection of the quasi-LCWF sharpens with increasing $P_z$ and approaches the valence
projection from below, while its value at $x=0$, where the valence amplitude vanishes,
decreases. The valence distribution $q_B(x)$ in Fig.~\ref{fig:lcwfproj}(b), on the other hand,
follows from the square of the light-cone wavefunction
\begin{equation}
\begin{gathered}
q_B(x)=\Nc\,
{\cal N}_2^{-1}\int_0^{1-x}\dd x_2\,\abs{\phi_B(x,x_2,1-x-x_2)}^2,\\
{\cal N}_2=\int_\triangle\abs{\phi_B}^2
\end{gathered}
\label{eq:valencepdf}
\end{equation}
and provides a light-cone reference for the non-singlet quasi-PDF $\tilde q^{(-)}(x)$ of
Eq.~\eqref{eq:cparity}. Both distributions integrate to $\Nc$ and, as shown in
Fig.~\ref{fig:lcwfproj}(b), the quasi-PDF at $P_z/g=8.02$ peaks at a similar momentum fraction but is
broader than $q_B$ and remains finite at $x=0$, as expected for the finite-momentum smearing of the
quasi-distribution.

The two calculations are complementary. The tensor-network calculation includes the higher Fock
components of the baryon but is carried out at finite momentum, while the valence calculation is
formulated directly on the light cone but restricted to the three-quark sector. The approach of
$\tilde\phi_1$ toward the valence projection with increasing momentum suggests that at this quark
mass the longitudinal structure of the baryon is dominated by its three-quark component, while a
quantitative statement on the contribution of the higher Fock sectors requires the light-cone limit
of the quasi-LCWF. The obtained antiquark distribution of the baryon is consistent with this picture. At the computed momenta the
ratio of the antiquark distribution $\bar q(x)=-\tilde q(-x)$ to the quark distribution is of order
$10^{-3}$ at $x=0.2$ and falls steeply with $x$. It is thus smaller than the power corrections of
order $M_B^2/P_z^2$ that separate the quasi-PDF from its light-cone limit.

\section{Conclusions}
\label{sec:conclusions}


We have used a Hamiltonian formulation of $SU(3)$ QCD in 1+1 dimensions to calculate the spectrum and
quark structure of baryons with $SU(3)$-symmetric matrix product states. Gauss’s law eliminates the spatial
gauge links, leaving a fermionic Hamiltonian with a long-range Coulomb interaction. In the color-singlet
sector, this interaction becomes a translation-invariant linear potential. The tensor network enforces the
singlet constraint and, in the baryon sector, unit baryon number at every bond dimension.

Since the baryon is a quasiparticle excitation of the uniform vacuum with exact lattice momentum,
boosted states require neither a variational momentum constraint nor real-time evolution. We have
found that the continuum spectrum agrees with the sine-Gordon predictions at small quark mass,
approaches the heavy-quark limit at large mass, agrees with DLCQ where both are available and lies
below the valence Faddeev estimates. Matrix elements between the stored quasiparticles give the
forward and off-forward bilocal correlators as well as the vacuum-to-baryon trilinear amplitude. The quasi-PDF satisfies both the fermion-number and the momentum sum rule and contracts toward the light-cone support with
increasing momentum, while its maximum, like that of the valence distribution, lies below equal
momentum sharing.
The resulting charge form factor agrees between lattice spacings at fixed momentum transfer, and
the real part of the quasi-LCWF peaks at equal momentum fractions. The valence solution of Appendix~\ref{app:valence} provides a three-quark approximation
and an upper bound on the mass. Since higher Fock sectors can modify the three-quark component of
the baryon, the coincidence of the symmetric maxima of the valence solution and of the quasi-LCWF
does not imply that their light-cone limits agree.

The light-cone limit of the quasi-PDF and quasi-LCWF shapes requires the continuum limit at fixed
physical momentum followed by the large-momentum limit, which is the most immediate extension of
the present work. Additional flavors would give access to the flavor structure of baryons and to
flavor-dependent parton distributions within the same gauge-eliminated Hamiltonian, and the method
extends to excited baryons and to multi-baryon sectors, which are increasingly demanding for
Euclidean methods.

\section*{Acknowledgements}
We would like to thank Jake Montgomery for useful discussions. This material is based upon work supported by the U.S. Department of Energy, Office of Science, National Quantum Information Science Research Centers, Quantum Systems Accelerator (Award No. DE-SCL0000121, S.G.). Additional support is acknowledged from the U.S. Department of Energy, Office of Science, Office of Nuclear Physics, Inqubator for Quantum Simulation (IQuS) under Award Number DOE
(NP) Award DE-SC0020970 (S.G.). F.H. is supported by the Austrian Science Fund (FWF), project 10.55776/J4854. T.R. and F.R. are supported by the U.S. Department of Energy, Office of Science, Office of Nuclear Physics, Early Career Program under contract No. DE-SC0025881.
This work is also supported by the
Office of Science, U.S. Department of Energy under Contract No.\ DE-FG-88ER40388.
 This research is also 
supported in part within the framework of the Quark-Gluon Tomography (QGT) Topical Collaboration, under contract no.\ DE-SC0023646. We acknowledge the use of {\tt Codex} and {\tt Claude Code}.
This work was also supported, in part, by the Department of Physics and the College of Arts and Sciences at the University of Washington.
This research used resources of the National Energy Research Scientific Computing Center (NERSC), a U.S. Department of Energy Office of Science User Facility, under NERSC award NP-ERCAP0037787. This work was enabled, in part, by the use of advanced computational, storage and networking infrastructure provided by the Hyak supercomputer system at the University of Washington.
We thank Stony Brook Research Computing and Cyberinfrastructure and the Institute for Advanced Computational Science at Stony Brook University for access to SeaWulf. The system was funded by National Science Foundation award 1531492 and Major Research Instrumentation award 2215987, with matching funds from Empire State Development's Division of Science, Technology and Innovation (NYSTAR) under contract C210148. 

\appendix

\section{Finite Lattice and Qudit Encoding}
\label{app:finite}

In this appendix, we collect the formulation on a finite open lattice of $N$ sites, which in
contrast to the translationally invariant lattice of Sec.~\ref{sec:imps} requires explicit boost
and momentum operators, as well as a preparation of boosted states. On a finite lattice, the three color modes at each site span the local Fock basis
\begin{equation}
\begin{gathered}
\ket{\hat n_{n,r},\hat n_{n,g},\hat n_{n,b}}\;\longleftrightarrow\;\ket{s_n},\\
\ket{s_n}\in\{\ket{0},\ket{r},\ket{g},\ket{b},\ket{rg},\ket{rb},\ket{gb},\ket{rgb}\},
\end{gathered}
\label{eq:qudit}
\end{equation}
which is the same basis that encodes a single eight-dimensional qudit~\cite{Illa:2024kmf} suitable for quantum simulations of QCD$_2$.
The finite-lattice matrix product states presented here were computed with
{\tt ITensor}~\cite{Fishman:2020gel} on the basis of Eq.~\eqref{eq:qudit} and
conserve the $U(1)^3$ of the three color numbers. In the meson
sector a color-octet quark-antiquark pair then carries the same conserved charges as the singlet
meson. We suppress the octet by adding $\lambda_Q\sum_A(Q^A_{\rm tot})^2$ to the Hamiltonian
with $\lambda_Q=2$ chosen for the numerical simulations. The baryon is obtained from a three-quark color-singlet initial state without any penalty terms.

The lattice boost generator is the position-weighted Hamiltonian density
\begin{equation}
K_{\mathrm{QCD}_2}=a\sum_n n\,h_n.
\end{equation}
Together with Eqs.~\eqref{eq:qcdhop}-\eqref{eq:qcdcoul}
it splits into hopping, mass, and Coulomb terms
\begin{equation}
    K_{\mathrm{QCD}_2}=K_{\rm hop}+K_m+K_C,
\end{equation}
respectively, and where
\begin{align}
K_{\rm hop}&=\frac12\sum_{n=1}^{N-1}\qty(n+\tfrac12)
\nonumber\\
&\quad\times\sum_c\qty(\psi^\dagger_{n,c}\psi_{n+1,c}+\psi^\dagger_{n+1,c}\psi_{n,c}),
\label{eq:khop}\\
K_m&=ma\sum_{n=1}^{N}n\,(-1)^{n-1}\sum_c\hat n_{n,c},
\label{eq:kmass}\\
K_C&=\frac{g^2a^2}{2}\sum_{n=1}^{N-1}\qty(n+\tfrac12)\sum_{A=1}^{8}\mathcal E^A_n\mathcal E^A_n .
\label{eq:kcoul}
\end{align}
Each term of Eqs.~\eqref{eq:qcdhop}-\eqref{eq:qcdcoul} is weighted by the coordinate of the link or
site on which it resides, with the link between sites $n$ and $n+1$ at $n+\tfrac12$. On a large lattice we measure the weights from the center rather than
from the left edge, which shifts $K$ by a multiple of $H$ and leaves the commutators below
unchanged. With the momentum operator of Eq.~\eqref{eq:Pz} and the continuum identification
\begin{equation}
    K_{\mathrm{QCD}_2}\to+\int\!\dd z\,z\,T^{00},
\end{equation}
the operator
\begin{equation}
    e^{+i\chi K_{\mathrm{QCD}_2}}
\end{equation}
applies a boost toward positive momentum. This deviates from the convention chosen in Refs.~\cite{Grieninger:2024cdl,Grieninger:2025mbm}, but leaves the physics unchanged.

Once the rest state $\ket{B(0)}$ has been prepared, there are two ways to obtain the baryon at
finite momentum. The first is by directly applying the boost operator $\ket{B(P_z)}=e^{+i\chi K_{\mathrm{QCD}_2}}\ket{B(0)}$ with $P_z=M_B\sinh\chi$, implemented in Refs.~\cite{Grieninger:2024cdl,Grieninger:2025mbm} as a
real-time evolution with the time-dependent variational principle (TDVP)~\cite{Haegeman:2011zz}. Its cost
grows with $\chi$ and is dominated by the long-range Coulomb term.

The second targets the boosted state directly as the lowest state of the moving-frame Hamiltonian, which in the continuum follows from conjugation with the boost operator
\begin{equation}
\begin{split}
H_{\mathrm{QCD}_2}(\chi)&\equiv
e^{+i\chi K_{\mathrm{QCD}_2}}H_{\mathrm{QCD}_2}e^{-i\chi K_{\mathrm{QCD}_2}}\\
&=\cosh\chi\,H_{\mathrm{QCD}_2}-\sinh\chi\,P_z ,
\end{split}
\label{eq:Hchi}
\end{equation}
so that a state at rest with mass $M$ acquires
\begin{equation}
E(\chi)=M\cosh\chi ,\qquad P_z(\chi)=M\sinh\chi .
\label{eq:EPchi}
\end{equation}
On the lattice a minimization of Eq.~\eqref{eq:Hchi} collapses onto states at the edge of the
Brillouin zone. We therefore minimize with density-matrix renormalization group (DMRG)
sweeps~\cite{White:1992zz} the momentum-pinned Hamiltonian
\begin{equation}
H_{\rm pin}=H_{\mathrm{QCD}_2}+\lambda\qty(P_z-p_t)^2+\mu\,P_z ,
\label{eq:Hpin}
\end{equation}
adjusting $\mu$ until $\expval{P_z}=p_t$, at which point $\mu=-p_t/E_t$ with
$E_t=\sqrt{M^2+p_t^2}$, and $H_{\rm pin}$ is, up to the factor $E_t/M$, Eq.~\eqref{eq:Hchi} at
$M\sinh\chi=p_t$ plus the quadratic penalty term. In practice, we find that a moderate value of $\lambda$ is sufficient.

\begin{figure}[t]
\centering
\includegraphics[width=\columnwidth]{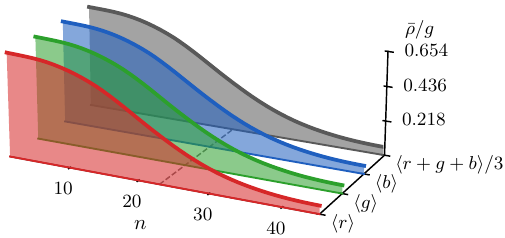}
\caption{Color-resolved excess density per unit length of the rest baryon on the finite lattice,
taken against the interacting vacuum, at $N=90$, $ga=0.0333$, $m/g=0.5$, and $D=400$.}
\label{fig:density}
\end{figure}

Figure~\ref{fig:density} shows the color-resolved excess density of the rest baryon over the
physical cells $b$, each made up of the sites $2b-1$ and $2b$
\begin{equation}
\delta n_{b,c}=\sum_{n=2b-1}^{2b}\qty(\matrixel{B}{\hat n_{n,c}}{B}-\matrixel{\Omega}{\hat n_{n,c}}{\Omega}) ,
\end{equation}
where $\ket{\Omega}$ is the interacting vacuum and each color separately integrates to unity. The baryon is found to bind to the boundary of the open
lattice, and its profile is not symmetric about the midpoint. This asymmetry is not a
discretization artifact, which can be understood as follows. With an even number of sites $N$, the reflection $n\to N+1-n$ has its axis
on a bond, where the staggered mass term in Eq.~\eqref{eq:qcd2ham} changes sign, so that
$R\,H(m)\,R^\dagger=H(-m)$ and the reflection $R$ alone is not a symmetry. The residual symmetry
combines $R$ with particle-hole conjugation and $\mathbf 3\to\bar{\mathbf 3}$, corresponding to the
conserved CP symmetry, which maps $N_B\to-N_B$ and relates the baryon to the antibaryon as
$\rho_B(n)=-\rho_{\bar B}(N+1-n)$. We have checked numerically that baryon and antibaryon are
degenerate and that reversing the sign of the staggered mass exchanges their positions. The binding to the boundary, together with the finite bond dimension, places the finite-lattice baryon mass somewhat below the bulk mass of Sec.~\ref{sec:spectrum}.

\begin{figure}[t]
\centering
\includegraphics[width=\columnwidth]{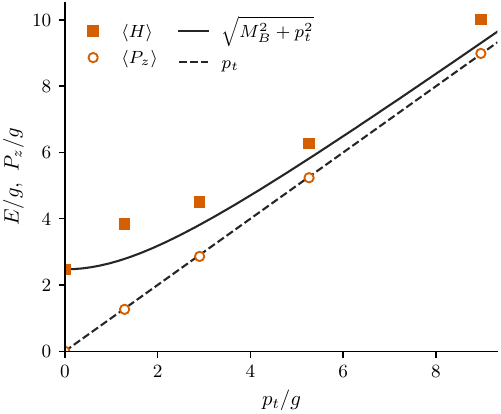}
\caption{Energy above the vacuum and momentum of pinned baryon states on the finite lattice
against the target momentum $p_t$, with the continuum values $\sqrt{M_B^2+p_t^2}$ and $p_t$, at
$N=90$, $ga=0.0333$, $m/g=0.5$ and $D=400$.}
\label{fig:dispersion}
\end{figure}

In Fig.~\ref{fig:dispersion} we test Eq.~\eqref{eq:EPchi} on pinned states. The expectation value
of Eq.~\eqref{eq:Pz} follows the target $p_t$ over the whole sequence of momenta, since those are the optimization targets. The energy, on the other hand, is not constrained by the pin and overshoots $\sqrt{M_B^2+p_t^2}$, since the eigenstates of Eq.~\eqref{eq:Hpin} carry a nonzero momentum variance and hence an energy above the eigenvalue
at the target.

\begin{figure}[ht]
\centering
\includegraphics[width=\columnwidth]{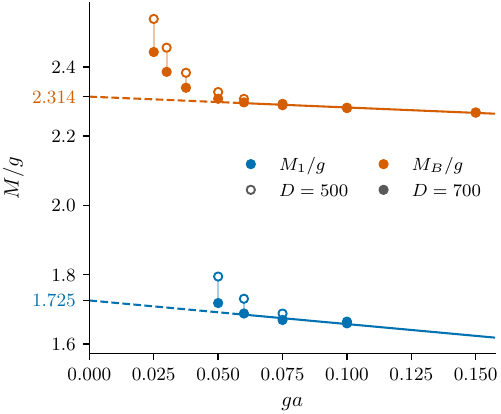}
\caption{Baryon and meson masses on the finite lattice against the lattice spacing at fixed system size
$gNa=3$, $m/g=0.5$, and at two bond dimensions.}
\label{fig:mass_scan}
\end{figure}

Figure~\ref{fig:mass_scan} shows the baryon and meson masses on the finite lattice against $ga$ at fixed system size $gNa=3$. As the gap between $D=500$ and $D=700$ shows, the rise of
$M_B$ toward small $a$ is due to bond dimension truncation rather than discretization. While the vacuum energy diverges as $1/a^2$, $M_B$ is almost independent of $a$ in the range shown, so that the relative
precision required of the bond dimension tightens as $a^2$. The meson carries more entanglement, and at matched $(a,D)$ its bond-dimension gap is considerably larger than that of the baryon.

\begin{figure*}[t]
\centering
\begin{subfigure}[b]{0.49\textwidth}
  \centering
  \includegraphics[width=\linewidth]{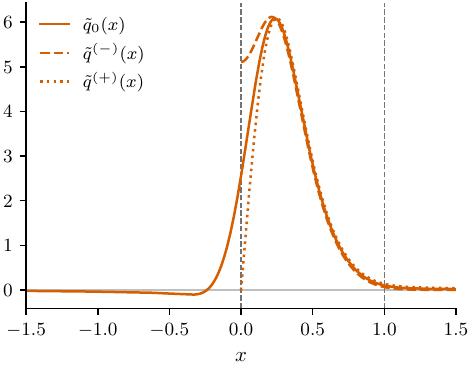}
  \caption{}
  \label{subfig:finite_qpdf}
\end{subfigure}
\hfill
\begin{subfigure}[b]{0.49\textwidth}
  \centering
  \includegraphics[width=\linewidth]{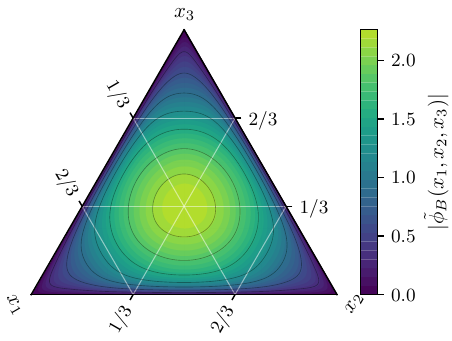}
  \caption{}
  \label{subfig:finite_qlcwf}
\end{subfigure}
\caption{Baryon quasi-distributions on the finite lattice at $N=90$, $ga=0.0333$, $m/g=0.5$ and
$D=400$. (a) Quasi-PDF at $p_t/g=8.97$. (b) Quasi-LCWF at
$p_t/g=8.97$.}
\label{fig:finite_quasi}
\end{figure*}

Figure~\ref{fig:finite_quasi} shows the quasi-PDF and quasi-LCWF obtained with the same operators on
the pinned states, with an additional sum over operator centers $X$ in Eq.~\eqref{eq:centersum}. The quasi-PDF
resembles the infinite-lattice result in Fig.~\ref{fig:qpdf}(a) of Sec.~\ref{sec:quasi-pdf-results}, while $\expval{x}$ lies above $1/3$,
since the pinned states are not momentum eigenstates. Similarly, the quasi-LCWF peaks at the symmetric point (Sec.~\ref{sec:quasi-lcwf-results}). Due to their poor convergence on the finite lattice, we do not present the quasi-GPDs obtained there.

\section{Unstaggering Procedure and Dirac Structures}
\label{app:unstagger}

In this appendix we derive how the four sublattice channels of a staggered bilinear map onto Dirac
structures. Since the Dirac index corresponds to the parity of the sublattice, a bilinear with a
definite Dirac structure is a definite combination of the four channels labeled by the parities
of its two endpoints.

At half filling the hopping term of Eq.~\eqref{eq:qcdhop} has its Fermi points at the lattice
momenta $\pi/2$ and $-\pi/2$ per site, which the staggered mass couples. The low-energy modes sit
around these points, so that the lattice field is modulated by the
staggered phase $i^{\,n}$ or $(-i)^n$. The two Fermi
points of opposite chirality form one Dirac fermion, so that the two-site cell carries the two
Dirac components and the Hamiltonian formulation has no taste doubling in two
dimensions~\cite{Banks:1975gq,Susskind:1976jm}. Expanding about both points at once
\begin{equation}
\psi_n=i^{\,n}\varphi_+(na)+(-i)^{\,n}\varphi_-(na) ,
\label{eq:slowfields}
\end{equation}
with $\varphi_+$ and $\varphi_-$ varying on scales $\gg a$, and substituting into
Eq.~\eqref{eq:qcd2ham} while keeping the non-oscillating terms, gives the Dirac Hamiltonian for the spinor $(\varphi_-,\varphi_+)^T$ in the basis
\begin{equation}
\gamma^0=-\sigma^1,\qquad\gamma^1=i\sigma^2,\qquad
\gamma^5\equiv\gamma^0\gamma^1=\sigma^3 ,
\label{eq:gammas}
\end{equation}
with the bilinears
\begin{equation}
\begin{aligned}
\bar\psi\gamma^0\psi&=\varphi^\dagger_-\varphi_-+\varphi^\dagger_+\varphi_+ ,\\
\bar\psi\gamma^1\psi&=\varphi^\dagger_-\varphi_--\varphi^\dagger_+\varphi_+ ,\\
\bar\psi\psi&=-\qty(\varphi^\dagger_+\varphi_-+\varphi^\dagger_-\varphi_+) .
\end{aligned}
\label{eq:bilinears}
\end{equation}
In $1+1$ dimensions there is no independent axial structure, since $\gamma^0\gamma^5=\gamma^1$ and
$\gamma^1\gamma^5=\gamma^0$, so there are no separate helicity distributions. Inverting
Eq.~\eqref{eq:slowfields} on the two sites of a cell gives the two components
\begin{equation}
\begin{aligned}
L(b)&\equiv\tfrac12\,(-i)^{b}(\psi_b-i\,\psi_{b+1})\\
&=\varphi_+\big((b+\tfrac12)a\big)+\order{a} ,\\
R(b)&\equiv\tfrac12\,i^{\,b}(\psi_b+i\,\psi_{b+1})\\
&=\varphi_-\big((b+\tfrac12)a\big)+\order{a}
\end{aligned}
\label{eq:RL}
\end{equation}
for $b$ on either sublattice. Since $\bar\psi\gamma^+\psi=2\varphi^\dagger_-\varphi_-$ with
$\gamma^+=\gamma^0+\gamma^1$, the good component of a hadron with $P_z>0$ is $R$, whereas the plain
sum $\psi_b+\psi_{b+1}=(1-i)(-i)^bR(b)+(1+i)\,i^{\,b}L(b)$ of a cell weighs both components
equally.

For arbitrary separation $s$, with the slow fields evaluated at $na$ and $(n+s)a$ and color
indices suppressed, we find
\begin{equation}
\begin{split}
\psi^\dagger_n\psi_{n+s}
={}&i^{\,s}\varphi^\dagger_+\varphi_++(-i)^{\,s}\varphi^\dagger_-\varphi_-\\
&+(-1)^n\qty[(-i)^{\,s}\varphi^\dagger_+\varphi_-+i^{\,s}\varphi^\dagger_-\varphi_+] .
\end{split}
\label{eq:masterphase}
\end{equation}
Every bilocal thus carries the staggered phase $i^{\,s}$ or its conjugate, and the raw correlator
oscillates in $s$. Summing over the center at fixed $s$ with equal weight on both
sublattices removes the $(-1)^n$ terms and leaves the vector structures, while the
$(-1)^n$-weighted combinations retain the chirality-mixing scalar and pseudoscalar channels. At
$s=0$ this reduces to the familiar staggered projection, where the unweighted sum gives the charge
and the $(-1)^n$-weighted sum the chiral condensate $-\bar\psi\psi$~\cite{Kogut:1974ag,Banks:1975gq},
and Eq.~\eqref{eq:masterphase} generalizes it to nonzero separation.

Even separations $s=2\ell$ populate the same-parity channels and odd separations
$s=2\ell+1$ the cross channels. Using $i^{2\ell}=(-1)^\ell$ in Eq.~\eqref{eq:masterphase}, the
even channel gives the $\gamma^0$ Ioffe-time distribution
\begin{equation}
M_0(\ell)=(-1)^\ell\,S(2\ell,\Delta_z) ,
\qquad
\nu_\ell=2aP_z\ell ,
\label{eq:unstagger0}
\end{equation}
sampled on the grid of step $2aP_z$ that contains $\nu=0$. The odd separations carry the $\gamma^1$
structure on the grid offset by half a cell.

\section{Convergence and Systematics}
\label{app:convergence}

In this appendix we discuss the convergence of the results of Sec.~\ref{sec:results} in the bond
dimension and the lattice spacing. At fixed bond dimension the truncation of the hopping energy
adds a term proportional to $1/a$ to the masses, so that the spectrum at each spacing is first
extrapolated in $D$ and then fitted in $a$, with uncertainties obtained by varying both fits. The
quasi-distributions, on the other hand, are shown at finite bond dimension and at momenta away
from the Brillouin-zone edge $\abs{P_z}=\pi/(2a)$, where the quasiparticle energies follow
$E(P_z)=\sqrt{M_B^2+P_z^2}$ up to lattice corrections. While the
sum rules of the quasi-PDF hold at every bond dimension, its maximum still grows with the bond
dimension, by more at the finest spacing. The form factors are converged in the bond dimension at
small $-t$ and still decrease with it at the largest transfers, where they are therefore upper bounds. The quasi-LCWF, on the other hand, does not change
visibly with the bond dimension, and its systematics come from the discretization instead, since
its good component, Eq.~\eqref{eq:goodblock}, can be built on cells starting on either sublattice, and the difference between the two choices decreases linearly with $a$, as
expected from the leading correction in Eq.~\eqref{eq:RL}. Since additionally the trilinear operator is measured
only up to a maximal separation of $n_{\max}$ sites, Eq.~\eqref{eq:qLCWF-disc} resolves each
momentum fraction to
\begin{equation}
\delta x\simeq\frac{\pi}{aP_z\,n_{\max}} ,
\label{eq:lcwfresolution}
\end{equation}
with the same physical separation $an_{\max}$ at all three spacings, at which the amplitude has
decayed, so that the resolution improves as $1/P_z$.

\section{Heavy-Quark Limit of the Baryon}
\label{app:heavy}

In this appendix we derive the heavy-quark limit of the baryon mass used in
Sec.~\ref{sec:spectrum}. For $m\gg g$ the leading baryon Hamiltonian consists of the
nonrelativistic kinetic energy and the static color potential of three quarks in a singlet. Since
each pair has $\expval{T^A_iT^A_j}=-C_{qq}=-2/3$, with $C_{qq}=(\Nc+1)/(2\Nc)$, Gauss's law gives
\begin{equation}
\begin{split}
V(y_1,y_2,y_3)&=\frac{g^2C_{qq}}{2}\sum_{i<j}\abs{y_i-y_j}\\
&=\frac{g^2}{3}\sum_{i<j}\abs{y_i-y_j} ,
\end{split}
\label{eq:heavypot}
\end{equation}
with $y_i$ the quark positions and the additive constant fixed such that coincident charges have
vanishing string energy. At total momentum zero we introduce the Jacobi variables
\begin{equation}
\begin{gathered}
k_\rho=p_1-p_2,
\qquad
k_\lambda=\frac{p_1+p_2-2p_3}{\sqrt3} ,\\
\rho=y_1-y_2,
\qquad
\lambda=\frac{y_1+y_2-2y_3}{\sqrt3} .
\end{gathered}
\label{eq:jacobi}
\end{equation}
Since $\sum_ip_i^2=(k_\rho^2+k_\lambda^2)/2$ and $\sum_ip_iy_i=(k_\rho\rho+k_\lambda\lambda)/2$ in the
rest frame, the kinetic energy $\sum_ip_i^2/(2m)$ becomes $-(\partial_\rho^2+\partial_\lambda^2)/m$,
and the leading bound-state equation reads
\begin{equation}
\begin{split}
&\Bigg[-\frac1m\qty(\partial_\rho^2+\partial_\lambda^2)
+\frac{g^2}{3}\bigg(\abs{\rho}+\frac{\abs{\rho+\sqrt3\lambda}}{2}\\
&\qquad+\frac{\abs{\rho-\sqrt3\lambda}}{2}\bigg)\Bigg]w(\rho,\lambda)=E_{\rm rel}\,w(\rho,\lambda) ,\\
&M_B=3m+E_{\rm rel} .
\end{split}
\label{eq:heavyquark}
\end{equation}
Balancing kinetic and potential energy gives a size scaling as $(mg^2)^{-1/3}$ and
$E_{\rm rel}\propto(g^4/m)^{1/3}$, so that $E_{\rm rel}/m\to0$ for $m/g\to\infty$ and
$M_B/m\to3$, recovering the expected heavy-quark limit.

\section{Baryon Light-Cone Wavefunction in the Valence Approximation}
\label{app:valence}

In this appendix we set up the light-cone equation for the $\Nc=3$ baryon restricted to the
three-quark Fock sector and solve it variationally, which gives the valence LCWF and PDF presented together with the tensor network results in the main text. For equal
quark masses this equation reads
\begin{align}
&M_B^2\,\phi_B(x_1,x_2,x_3)
\nonumber\\
&\quad=m^2\qty(\frac{1}{x_1}+\frac{1}{x_2}+\frac{1}{x_3})\phi_B(x_1,x_2,x_3)
\nonumber\\
&\quad-\frac{g^2C_{qq}}{\pi}\sum_{1\le i<j\le3}
\mathbf{PP}\!\int_0^{x_i+x_j}\!\!\dd y
\nonumber\\
&\times\frac{\phi_B(\ldots,y,\ldots,x_i+x_j-y,\ldots)-\phi_B(x_1,x_2,x_3)}{(y-x_i)^2} ,
\label{eq:master3fock}
\end{align}
with $\mathbf{PP}$ the principal value, $m$ and $g$ the quark mass and coupling of
Eq.~\eqref{eq:qcd2ham}, $C_{qq}=(\Nc+1)/(2\Nc)$ the color factor of a quark pair in the
antisymmetric (antitriplet) state, and
\begin{equation}
\begin{gathered}
0\le x_i\le1,
\qquad x_1+x_2+x_3=1,\\
\phi_B(x_1,x_2,x_3)=\phi_B(x_{\sigma(1)},x_{\sigma(2)},x_{\sigma(3)})
\quad(\sigma\in S_3) .
\end{gathered}
\label{eq:simplexconstraints}
\end{equation}
The pairwise kernel is the baryonic analog of the meson light-front kernel of
't~Hooft~\cite{tHooft:1974pnl,Ambrosino:2023dik}, with $C_{qq}$ in place of
$C_F=(\Nc^2-1)/(2\Nc)$. With the subtracted kernel the kinetic term carries the bare quark mass $m$,
while in the unsubtracted form it carries $m^2-g^2C_F/\pi$. Since the light-front Hamiltonian is
restricted to the three-quark sector, the lowest eigenvalue of Eq.~\eqref{eq:master3fock} is an
upper bound on $M_B^2$, which gives the valence Faddeev masses of Ref.~\cite{Zahed:2026tvg}
compared in Sec.~\ref{sec:spectrum}. A quark sees the other two as an antitriplet, with
$2C_{qq}=C_F$ at $\Nc=3$, so that the equation is controlled entirely by the same dimensionless
ratio as the meson problem at equal quark mass
\begin{equation}
\omega=\frac{\pi m^2}{g^2C_F} .
\label{eq:ratio}
\end{equation}
We solve Eq.~\eqref{eq:master3fock} with a polynomial ansatz obeying the Dirichlet boundary
conditions $\phi_B|_{x_i=0}=0$, which has to reproduce the endpoint singularities of the kinetic
term. Taking $x_1\to0$ at fixed $x_2,x_3$ with $\phi_B=x_1^\beta u(x_2,x_3)[1+\order{x_1}]$ and
$\beta>0$, the two pairwise kernels involving quark $1$ are singular and together carry the color
factor $2C_{qq}=C_F$. Matching the $x_1^{\beta-1}$ singularities then gives, as in the mesonic
't~Hooft problem, the transcendental endpoint condition
\begin{equation}
\omega=1-\pi\beta\cot(\pi\beta) .
\label{eq:betaeq}
\end{equation}
The symmetric Dirichlet wavefunction thus has the universal boundary form
\begin{equation}
\phi_B(x_1,x_2,x_3)=(x_1x_2x_3)^\beta\,\varrho(x_1,x_2,x_3) ,
\label{eq:boundaryfactor}
\end{equation}
with $\varrho$ finite on the simplex and, by $S_3$ symmetry, the same exponent on every face. For small $\omega$ one has $\beta=\sqrt{3\omega/\pi^2}\,[1+\order{\omega}]\ll1$.

Since $x_1+x_2+x_3=1$, every totally symmetric polynomial on the simplex is a polynomial in the two remaining elementary symmetric invariants
\begin{equation}
\eTwo=x_1x_2+x_2x_3+x_3x_1,
\qquad
\eThree=x_1x_2x_3.
\label{eq:elementary}
\end{equation}
A natural Dirichlet ansatz is therefore given by
\begin{equation}
\phi_B(x_1,x_2,x_3)=(x_1x_2x_3)^\beta
\sum_{2p+3q\le\Lambda}c_{pq}\,\eTwo^{\,p}\,\eThree^{\,q} ,
\label{eq:ansatz}
\end{equation}
with $\Lambda$ the truncation order. By construction, this ansatz satisfies the Dirichlet conditions, total $S_3$ symmetry and regularity on the simplex term by term. At lowest order, $\Lambda=0$, the normalized trial wavefunction is fixed by the endpoint exponent
\begin{equation}
\phi_B^{(0)}(x_1,x_2,x_3)
=\qty[\frac{\Gamma(6\beta+3)}{\Gamma(2\beta+1)^3}]^{1/2}(x_1x_2x_3)^\beta ,
\label{eq:lowestsol}
\end{equation}
which is the baryonic analog of the leading Jacobi trial function used for mesons. At the next
truncation, $\Lambda=2$,
\begin{equation}
\begin{split}
\phi_B^{(2)}(x_1,x_2,x_3)
={}&(x_1x_2x_3)^\beta\\
&\times\qty[d_0+d_2\qty(\eTwo-\frac{2\beta+1}{2(3\beta+2)})] ,
\end{split}
\label{eq:nextsol}
\end{equation}
with $(d_0,d_2)$ obtainable in closed form. Integrating Eq.~\eqref{eq:lowestsol} over the two
spectator fractions gives the valence distribution as a Beta distribution
\begin{equation}
q_B^{(0)}(x)=\Nc\,\frac{\Gamma(6\beta+3)}{\Gamma(2\beta+1)\Gamma(4\beta+2)}\,
x^{2\beta}(1-x)^{4\beta+1} ,
\label{eq:qb0}
\end{equation}
which integrates to $\Nc$ for three valence quarks, with mean momentum fraction $\expval{x}=1/3$.

With the basis of Eq.~\eqref{eq:ansatz}, Eq.~\eqref{eq:master3fock} becomes a generalized
eigenvalue problem, which we solve by the Rayleigh-Ritz method. The resulting ground-state
amplitude and valence distribution at the quark mass $m/g=0.5$ are shown
in Figs.~\ref{fig:lcwf}(b) and \ref{fig:lcwfproj}(b) and compared with the tensor-network results in Sec.~\ref{sec:quasi-lcwf-results}. The
amplitude has its maximum at the symmetric point $x_1=x_2=x_3=1/3$, and the valence distribution
is narrower than the lowest-order form Eq.~\eqref{eq:qb0} at the same $\beta$. The valence mass lies above the continuum mass of the
full theory, as expected for the restricted Fock space. Eliminating
the higher Fock sectors would, however, induce an energy-dependent interaction in the three-quark
equation, which is omitted in Eq.~\eqref{eq:master3fock} and need not disappear at infinite
momentum. The coincidence of the maxima at $x_i=1/3$ thus compares the symmetry and shape of two
amplitudes without identifying the valence solution with the light-cone limit of the full theory.

\section{Meson Quasi-Distributions}
\label{app:meson}

The meson is an eigenstate of charge conjugation, which
exchanges the quark at $x>0$ with the antiquark at $x<0$
and reverses the sign of the quark-number density. Its
quasi-PDF is thus odd in $x$, and its valence combination
$\tilde q^{(-)}(x)=\tilde q(x)+\tilde q(-x)$ vanishes.
Since the quark-number current is odd under charge
conjugation, its matrix elements between meson states
vanish, and so does the meson charge form factor.

\begin{figure}[t]
\centering
\includegraphics[width=\columnwidth]{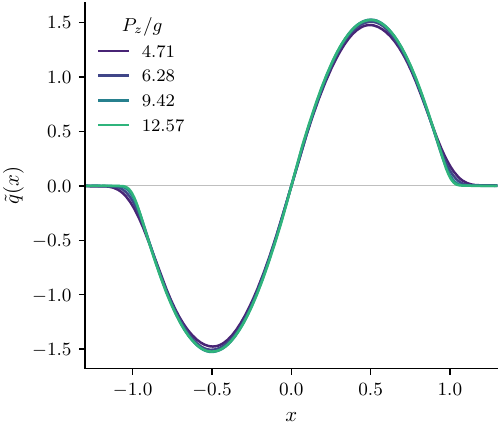}
\caption{Quasi-PDF of the lightest meson at $m/g=0.5$
and $ga=0.025$.}
\label{fig:mesonqpdf}
\end{figure}

Figure~\ref{fig:mesonqpdf} shows the quasi-PDF of the
lightest meson at $ga=0.025$, obtained with the construction
of Sec.~\ref{sec:quasi-pdf-definition} from its momentum
eigenstates. While its integral vanishes due to the absence
of a net charge, it satisfies the momentum sum rule
$\int x\,\tilde q\,\dd x=1$.
The quark part at $x>0$ peaks near $x=1/2$ and integrates
to one up to a deficit that decreases
with increasing momentum. Due to its smaller mass, the meson is closer to the light-cone limit than the baryon at the same momentum, and its quasi-PDF shows only a mild momentum dependence over the range shown.

As for the baryon in Sec.~\ref{sec:quasi-pdf-results},
we characterize the endpoint behavior by fitting the
quark distribution to $\tilde q(x)\sim x^\alpha(1-x)^\beta$.
At the largest momentum, smallest lattice spacing and
largest bond dimension, we find $\alpha=\beta=0.77$,
which extrapolate to $\alpha=\beta=0.97$ as $P_z\to\infty$.
These values are close to the lowest-order result
$\alpha=\beta=0.8$ obtained from the 't~Hooft wavefunction.
Indeed, the lowest-order light-front wavefunction
$\Psi_M(x)\sim[x(1-x)]^\kappa$ yields
\begin{equation}
    q_M(x)\sim x^{2\kappa}(1-x)^{2\kappa},
    \qquad \beta=\alpha.
\end{equation}
In contrast to the baryon, there is only one spectator,
and no additional longitudinal phase-space factor.
The extrapolated large-$x$ exponent is also close to
the Drell-Yan-West spectator counting expectation
$\beta=2n_s-1=1$ for $n_s=1$
~\cite{Drell:1969km,West:1970av}.
Together with the baryon results, this comparison
illustrates how the different endpoint powers emerge
from the longitudinal light-front dynamics and the
number of spectator quarks.

\clearpage
\bibliography{refs}

\end{document}